\documentclass[review]{elsarticle}

\usepackage{lineno,hyperref,eurosym}
\modulolinenumbers[5]

\journal{Communications in Nonlinear Science and Numerical Simulation}

\usepackage{newtxtext,newtxmath} 
\usepackage{booktabs}
\usepackage{longtable}
\usepackage{geometry}
\usepackage{makecell}
\usepackage{pdflscape} 
\usepackage[table]{xcolor}
\usepackage{colortbl}
\definecolor{LightRed1}{RGB}{255,220,220}
\usepackage{rotating}
\usepackage{amsmath}
\usepackage{nicefrac}
\usepackage{subcaption}
\usepackage{booktabs, makecell, longtable, array, xcolor, rotating}
\usepackage{microtype}
\usepackage[english]{babel}
\usepackage[utf8]{inputenc}
\usepackage{bm}
\usepackage{amsmath}
\usepackage{float}
\usepackage{hyperref}
\usepackage{caption}
\usepackage{graphicx}
\usepackage{multirow}
\usepackage{cleveref}

 \hypersetup{
    colorlinks,
    linkcolor={black!50!},
    citecolor={black},
    urlcolor={black}}

\usepackage{newtxtext,newtxmath} 
\usepackage{booktabs}
\usepackage{longtable}
\usepackage{geometry}
\usepackage{makecell}
\usepackage{pdflscape} 
\usepackage[table]{xcolor}
\usepackage{colortbl}
\definecolor{LightRed1}{RGB}{255,220,220}
\usepackage{rotating}
\usepackage{amsmath}
\usepackage{multirow}
\usepackage{nicefrac}
\usepackage{subcaption}
\usepackage{booktabs, makecell, longtable, array, rotating}
\usepackage{microtype}
\usepackage[english]{babel}
\usepackage[utf8]{inputenc}
\usepackage{bm}
\usepackage{tikz}
\usetikzlibrary{arrows.meta}
\usepackage{dblfloatfix} 
\usepackage{amsmath}
\usepackage{xcolor}
\usepackage{float}
\usepackage{mathrsfs}
\usepackage{hyperref}
\usepackage{graphicx} 
\usepackage{enumitem}

\setlist[itemize]{itemsep=1pt, topsep=2pt, parsep=0pt, partopsep=0pt}

 \hypersetup{
    colorlinks,
    linkcolor={black!50!},
    citecolor={black},
    urlcolor={black}}

\begin{document}

\begin{frontmatter}

\title{{Enhanced dynamical modeling of low-energy science orbits in the Saturnian multi-moon system}} 

\author[label1]{Chiara Pozzi}
\author[label2]{Mauro Pontani}
\author[label1]{Alessandro Beolchi}
\author[label3]{Hadi Susanto}
\author[label1,label5]{Elena Fantino$^*$}
\address[label1]{Department of Aerospace Engineering, Khalifa University of Science and Technology, P.O. Box 127788, Abu Dhabi, United Arab Emirates}
\address[label2]{Department of Mechanical and Aerospace Engineering, Sapienza Università di Roma, Rome, Italy}
\address[label3]{Department of Mathematics, Khalifa University of Science and Technology, P.O. Box 127788, Abu Dhabi, United Arab Emirates}
\address[label5]{Polar Research Center, Khalifa University of Science and Technology, P.O. Box 127788, Abu Dhabi, United Arab Emirates}
\cortext[cor]{Corresponding author: elena.fantino@ku.ac.ae (Elena Fantino). Manuscript submitted to Communications in Nonlinear Science and Numerical Simulation}

\begin{abstract}
This work addresses the dynamical modeling of low-energy trajectories to tour multi-moon planetary systems, with the aim of bridging the gap between solutions computed in three-body models and high-fidelity frameworks. Motivated by the interest of space agencies in the Saturnian system, this study focuses on the exploration of its five Inner Large Moons. Mapping low-energy solutions obtained in a planet-moon Circular Restricted Three-Body Problem (CR3BP) into an N-body ephemeris model is nontrivial. When propagating the initial states obtained in the simplified dynamical framework to high-fidelity dynamics, significant deviations from the original paths appear.
This contribution proposes and uses an intermediate model to design low-energy trajectories closely resembling the natural dynamics in high-fidelity systems, thereby reducing or potentially eliminating the need for corrective maneuvers. Starting from low-energy solutions computed in $J_2$-perturbed CR3BPs with Saturn and individual moons as primaries, this study first investigates the sensitivity to (i) the lunar orbital eccentricity and (ii) the gravitational action of additional bodies. The analysis determines that the time-varying distance between the primaries, driven by orbital eccentricity, is a significant source of deviation from the original trajectories. On this basis, a $J_2$-perturbed Elliptic Restricted Three-Body Problem is adopted, and then extended to include the effects of other massive bodies in the system (third-body perturbations). A multiple-shooting formulation is applied to transition the reference solutions to the intermediate model, yielding bounded halo-like trajectories and dynamically continuous low-energy connections between such bounded orbits. Both types of paths are meant to be flown as science orbits as part of an exploration tour of the five moons. Hence, the study includes an assessment of the mission-relevant observational performance (such as surface coverage and polar access) of the refined trajectories as compared with the original, low-fidelity solutions. The methodology can be applied to low-energy trajectory design in other multi-moon and, more generally, multi-body systems.
\end{abstract}
\end{frontmatter}

\section{Introduction}

Libration point orbits and their associated hyperbolic invariant manifolds (HIMs) in the Circular Restricted Three-Body Problem (CR3BP) provide a natural dynamical skeleton for trajectory design in multi-body systems~\cite{koon2000dynamical,gomez2003libration}.
They reveal low-energy pathways that enable prolonged access to scientifically relevant regions and natural transfers with limited propulsive cost, while organizing a design space that would be difficult to explore directly in a full-ephemeris model. These advantages make simplified frameworks such as the CR3BP natural starting points for generating reference trajectories for higher-fidelity design. However, a direct transition from a circular model to a full-ephemeris one can complicate the correction process. Thus, adopting a hierarchy of intermediate models may be advantageous \cite{deitos2017hierarchy}.


Early dynamical-systems studies addressed transfers between halo orbits~\cite{gomez1998study} and heteroclinic transport in planar and spatial three-body dynamics~\cite{koon2000heteroclinic,gomez2004connecting, ren2012two}. In the context of multi-moon exploration, Koon et al.~\cite{koon2002constructing} proposed the Petit Grand Tour, exploiting coupled planet--moon three-body dynamics to enable low-energy transfers and temporary capture around successive Jovian moons. Further developments addressed halo-to-halo transfers~\cite{lantoine2011near} and efficient moon-to-moon transfer design~\cite{fantino2017efficient,canales2022versatile}. Related Earth--Moon studies constructed manifold-based connections and assessed the validity of coupling distinct CR3BP models~\cite{canalias2006homoclinic,castelli2012regions}.
Low-energy science-orbit concepts around icy moons have been developed by exploiting the natural dynamical structures of the CR3BP. Salazar et al.~\cite{salazar2021observational} investigated the observational performance of homoclinic and heteroclinic connections between planar Lyapunov orbits in several planet-moon systems. This concept was subsequently extended to the spatial Saturn-Enceladus system by replacing the planar staging orbits with halo families, obtaining three-dimensional low-energy connections~\cite{fantino2020design}. Because these trajectories evolve in the proximity of Enceladus and under the strong oblateness of Saturn, their dynamical substitutes were recomputed in a $J_2$-CR3BP accounting for the polar flattening of both primaries~\cite{salazar2021science}. 
HIMs were also incorporated into an end-to-end concept for the close exploration of Saturn's Inner Large Moons (ILMs) by Fantino et al.~\cite{fantino2023end}. More recently, Pozzi et al.~\cite{pozzi2026low} extended the science-orbit analysis to Mimas, Enceladus, Tethys, Dione, and Rhea and combined the low-energy connections in the $J_2$-CR3BP with low-thrust inter-moon transfers, obtaining a complete three-dimensional tour with full lunar surface coverage.

The science-orbit solutions considered in these studies were generated within circular models. Their extension to higher-fidelity dynamical environments requires substitutes that account for other dominant perturbations, such as (i) the elliptic motion of the primaries and (ii) the gravitational action of bodies other than the two primaries. This need has motivated both the development of refined models and numerical correction techniques for transforming periodic and manifold-based solutions from circular to perturbed systems. For small-moon applications, Wiesel~\cite{wiesel1993stable} adopted Kozai's mean $J_2$-perturbed elliptic formulation~\cite{kozai1959motion} to describe the Mars--Phobos system, retaining the influence of Mars's oblateness on the relative motion of the primaries. Building on this approach, Chen et al.~\cite{chen2024stable} developed a $J_2$-Elliptic Restricted Three-Body Problem (ER3BP) in which the planet's $J_2$ modifies the elliptic motion of the primaries, while the nonspherical gravity of the moon acts solely on the spacecraft. 
For the Earth--Moon system, Park and Howell~\cite{park2024assessment} assessed the ER3BP and the bicircular restricted four-body problem as intermediate models, identifying primary-distance pulsation and solar gravity as key perturbations in the transition to ephemeris dynamics. Their subsequent study~\cite{park2025characterization} distinguished regions of the $L_2$ halo family with different transition behaviors and used the ER3BP to investigate the associated dynamical mechanisms. Complementary work by Sanaga et al.~\cite{sanaga2026unified} introduced a unified numerical framework with homotopy strategies for constructing invariant-torus counterparts across cislunar models of different fidelity.


When refined dynamical models are introduced, the symmetries and first integrals that facilitate trajectory design in the CR3BP are no longer available. However, CR3BP periodic orbits and manifold trajectories provide effective initial guesses for computing their counterparts in higher-fidelity models. Therefore, numerical correction methods are commonly used to transition low-fidelity reference geometries to more representative models. In single-shooting methods, the initial state is iteratively corrected to satisfy a prescribed set of constraints \cite{connor1984three}. Although effective for short arcs and moderately perturbed problems, this approach can become poorly conditioned for long and unstable trajectories. 
Multiple-shooting (MS) techniques mitigate this sensitivity by dividing the trajectory into shorter arcs and treating the states at the intermediate nodes as correction variables. MS methods have been applied to construct bounded or quasi-periodic counterparts of CR3BP orbits in higher-fidelity models \cite{deitos2017refinement}. Some formulations retain velocity discontinuities at nodes and interpret them as impulsive control maneuvers \cite{zimovan2023baseline,williams2017targeting}, whereas others seek a fully continuous natural trajectory.


Following the studies of
Refs.~\cite{fantino2023end,salazar2021science,pozzi2026low}, the Saturnian ILMs are selected as the celestial bodies of primary interest for the present investigation. Their different sizes, oblateness, orbital radii, and eccentricities provide a varied set of dynamical environments within the same planetary system, allowing the proposed methodology to be assessed under different conditions. The ILMs are also scientifically compelling targets, as the Cassini-Huygens mission revealed the diversity of this lunar system, while raising unresolved questions concerning its geological activity, internal structure, and possible subsurface oceans ~\cite{spilker2019cassini}. Among the ILMs, Enceladus is particularly interesting because its south-polar plumes provide direct access to material originating beneath the icy crust~\cite{mackenzie2016theo, miles2025endogenic}. 
ESA is currently studying L4, the first flagship mission of the Voyage~2050 programme, as a dedicated mission to Enceladus~\cite{esa2023enceladus}. Other ILMs, such as Mimas and Dione, may harbor subsurface oceans, although conclusive evidence is still lacking~\cite{buratti2018cold, dougherty2018review}.
Current planetary-science roadmaps emphasize in situ investigation of the moons of the giant planets and the use of low-altitude, high-inclination trajectories for gravity, magnetometry, and surface-mapping investigations~\cite{NAP26522,ESA_Moons_Giant_Planets_2024}. These scientific and operational requirements make the Saturnian system a suitable scenario for evaluating the bounded orbits, low-energy connections, and observational opportunities enabled by the proposed dynamical framework.

\indent This work builds on the studies presented in \cite{fantino2023end,salazar2021science,pozzi2026low} and extends the science-orbit design beyond the $J_2$-CR3BP, advancing toward a higher-fidelity trajectory-design framework for the exploration of multi-moon systems. Specifically, the present work has the following objectives:

\begin{itemize}
    \item quantify the sensitivity of $J_2$-CR3BP halo orbits to the elliptic motion of the primaries and to the gravitational
    action of additional bodies, identifying the most relevant perturbations;

    \item formulate an extended $J_2$-ER3BP accounting for the elliptic relative motion and the $J_2$ contributions of both primaries, together with point-mass perturbations from relevant external bodies using SPICE ephemerides~\cite{spicenaif};

    \item transition halo orbits and manifold-based connection candidates from
    the $J_2$-CR3BP to the target model through a multiple-shooting
    correction technique, obtaining finite-duration halo-like bounded trajectories and dynamically continuous low-energy connections;

   \item assess the surface coverage, accumulated visibility, polar access, and revisit intervals of the corrected science trajectories.
\end{itemize}

\indent The paper is organized as follows. Sections \ref{refframesection} and \ref{dynamical} introduce the reference frames and the dynamical models employed in this work. Section~\ref{subsec:reference_j2cr3bp} describes the generation of the $J_2$-CR3BP halo orbits and low-energy connection candidates used as reference solutions. Section~\ref{sec:perturbation_sensitivity} describes the perturbation analysis approach, whose results are presented in Section~\ref{subsec:pert_sens_results}.  Section~\ref{sec:generation_science_orbits} presents the MS technique employed to transition these solutions to the refined model. Section~\ref{subsec:ms_results} reports the corrected science orbits and evaluates their observational performance. Section~\ref{conclusions} concludes the paper by remarking on the main findings and outlining directions for future work. A preliminary version of this study was presented at the 77th International Astronautical Congress in Antalya, Turkey \cite{pozzi2026IAC}.
The following abbreviations are often used in tables and figures: S = Saturn,
Ti = Titan, Rh = Rhea, Di = Dione, Te = Tethys, En = Enceladus, Mi = Mimas.

\section{Reference frames}\label{refframesection}

This study employs different reference frames, both fixed-axes, denoted with $\mathcal{N}$, and rotating, denoted with $\mathcal{R}$. Let $m_1$ be Saturn and $m_2$ a selected moon. The barycenter of the Saturn-moon system is denoted by $O_B$, and the mass ratio is defined as
\begin{equation}
    \mu = \frac{m_2}{m_1+m_2}.
\end{equation}

\noindent The barycentric fixed-axes frame $\mathcal{N}_B = \{O_B; X,Y,Z\}$
has its origin at $O_B$ and is associated with the right-handed triad $
\{\boldsymbol{c}_1^B,\boldsymbol{c}_2^B,\boldsymbol{c}_3^B\}$. 
At the reference epoch $t_0$, $\boldsymbol{c}_1^B$ is aligned with the line joining the two primaries and points from the barycenter toward Saturn, $\boldsymbol{c}_3^B$ is parallel to the angular momentum vector of the Saturn-moon system, and $\boldsymbol{c}_2^B$ completes the right-handed triad. These axis directions remain fixed and do not rotate with the primaries.

\indent The barycentric synodic frame $\mathcal{R}_{S}=\{O_B;x,y,z\}$ shares its origin with $\mathcal{N}_B$. It is associated with the right-handed triad $\{\boldsymbol{i},\boldsymbol{j},\boldsymbol{k}\}$, where $\boldsymbol{i}$ points from the barycenter toward Saturn, $\boldsymbol{k}$ is aligned with the angular momentum vector of the system, and $\boldsymbol{j}$ completes the basis. In this frame, the positions of the primaries are
\begin{equation}
    \mathbf{r}_{1}^{S}
    =
    \begin{bmatrix}
    \mu D & 0 & 0
    \end{bmatrix}^{T},
    \quad
    \mathbf{r}_{2}^{S}
    =
    \begin{bmatrix}
    \left(\mu - 1 \right)D & 0 & 0
    \end{bmatrix}^{T},
    \label{eq:primary_positions_dimensional}
\end{equation}
where 1 denotes Saturn, 2 the selected target moon, and $D$ is the instantaneous distance between them. Since $D$ varies with the true anomaly $\theta$ of the primaries' relative orbit, the positions of the primaries in $\mathcal{R}_{S}$ are time varying.

The rotation of the synodic frame is not uniform in time. It is described by the argument of latitude of the Saturn-moon relative orbit,
\begin{equation}\label{udef}
    u = \omega + \theta,
\end{equation}
where $\omega$ is the argument of periapsis. Accordingly, the rotation matrix from $\mathcal{N}_B$ to $\mathcal{R}_{S}$ is defined as
\begin{equation}
    \underset{\mathcal{R}_{S} \leftarrow \mathcal{N}_B}{\mathbf{R}}
    =
    \mathbf{R}_3\left(u-u_0\right),
    \label{eq:rotation_inertial_to_syn}
\end{equation}
where $u_0=u(t_0)$. At $u=u_0$, the barycentric fixed-axes and synodic frames coincide.

\begin{figure*}[h]
  \centering
  \includegraphics[width=\textwidth]{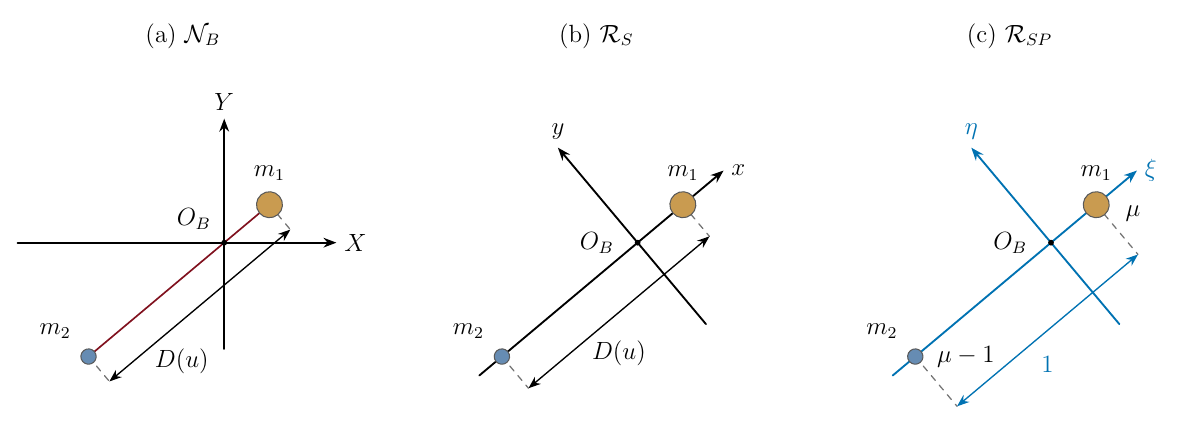}
  \caption{Barycentric reference frames: (a) fixed-axes,
  (b) synodic, and (c) synodic pulsating.}
  \label{fig:reference-framesfig}
\end{figure*}

\indent The barycentric synodic pulsating frame $\mathcal{R}_{SP} = \{O_B;\xi,\eta,\zeta\}$ is obtained by normalizing the coordinates of $\mathcal{R}_{S}$ through the instantaneous distance $D$. The two frames share the same origin and the same rotating triad $\{\boldsymbol{i},\boldsymbol{j},\boldsymbol{k}\}$. However, the coordinates in $\mathcal{R}_{SP}$ are dimensionless. If
\[
    \mathbf{r}
    =
    \begin{bmatrix}
    x & y & z
    \end{bmatrix}^{T},
    \qquad
    \boldsymbol{\rho}
    =
    \begin{bmatrix}
    \xi & \eta & \zeta
    \end{bmatrix}^{T},
\]
then
\begin{equation}
    \boldsymbol{\rho}
    =
    \frac{1}{D}\mathbf{r}.
    \label{eq:pulsating_coordinates}
\end{equation}
With this convention, the dimensionless positions of Saturn and the target moon are
\begin{equation}
    \boldsymbol{\rho}_1 =
    \begin{bmatrix}
    \mu & 0 & 0
    \end{bmatrix}^{T},
    \qquad
    \boldsymbol{\rho}_2 =
    \begin{bmatrix}
    \mu-1 & 0 & 0
    \end{bmatrix}^{T}.
    \label{eq:primary_positions}
\end{equation}

\noindent The three barycentric reference frames considered in this work are illustrated
in Fig.~\ref{fig:reference-framesfig}.


\section{Dynamical models} \label{dynamical}

This section introduces the main dynamical model adopted in this work. The complete formulation accounts for the elliptic relative motion and the $J_2$ contributions of both primaries, together with ephemeris-based point-mass perturbations from external bodies. Then, three reduced, simplified models are defined.

\subsection{Complete dynamical model \texorpdfstring{$M_f$}{Mf}}
\label{subsec:full_model}

\begin{figure}[h]
    \centering
    \includegraphics[width=0.5\textwidth]{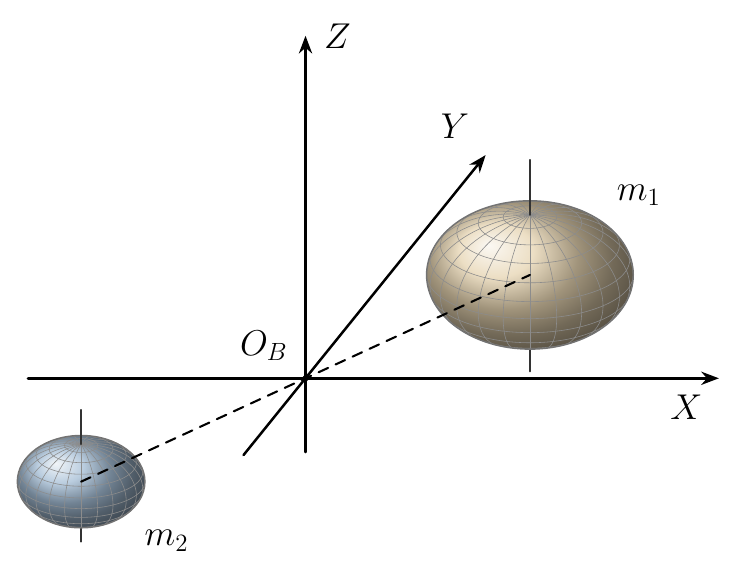}
    \caption{Barycentric inertial reference frame and schematic
    representation of two oblate, homogeneous spheroids with axes of maximum inertia parallel to each other. Not to scale.}
    \label{OblatePrimaries}
\end{figure}

Building on the $J_2$-CR3BP formulation adopted in previous work \cite{pozzi2026low}, the dynamical model is extended in this study to account for the elliptic motion of the primaries. The system consists of two massive bodies, Saturn and an ILM, moving about their common center of mass, and a third body of negligible mass (i.e., the spacecraft). The second zonal harmonic term is retained for both primaries to model their oblateness (see Table~\ref{tab:saturn_moons}). The resulting $J_2$-perturbed ER3BP considers two oblate spheroids of masses $m_1$ and $m_2$ separated by the instantaneous distance $D$ (see Fig.~\ref{OblatePrimaries}), with both their axes of maximum inertia assumed parallel to the orbital angular momentum of the system. The equations of motion are formulated in the barycentric synodic pulsating frame $\mathcal{R}_{SP}$ introduced in Section~\ref{refframesection}. For $e=0$, the present formulation reduces to the $J_2$-CR3BP which is used as the reference model.

\begin{table*}[t]
\caption{Mass, equatorial radius $R$, mean semimajor axis $\bar{a}$, orbital period $T$, orbital inclination, and eccentricity of the major moons of Saturn, together with the $J_2$ coefficients (raw data from \cite{spicenaif}).}
\centering
\small 
\begin{tabular}{@{}llllllll@{}}
\toprule
\text{Moon} & \text{Mass} & \text{$R$} & $\bar{a}$ & \text{$T$} & \text{Inclination} & \text{Eccentricity} & \text{$J_2$} \\ 
& \text{[$10^{20}$ kg]} & \text{[km]} & \text{[$10^3$ km]} & \text{[day]} & \text{[degree]} & - & - \\
\midrule
S  & $568.32 \cdot 10^{4}$ & 60268 & - & - & - & - & $1.6291 \cdot 10^{-2}$ \\ 
Mi & 0.3799 & 207.4 & 185.52 & 0.9424 & 1.53 & 0.0202 & $3.1089 \cdot 10^{-2}$ \\ 
En & 1.0805 & 256.6 & 238.02 & 1.3702 & 0.01 & 0.0045 & $5.4352 \cdot 10^{-3}$ \\ 
Te & 6.1742 & 540.4 & 294.66 & 1.8878 & 1.86 & 0.0001 & $9.4345 \cdot 10^{-3}$ \\ 
Di & 10.954 & 563.8 & 377.40 & 2.7369 & 0.02 & 0.0022 & $1.4368 \cdot 10^{-3}$ \\ 
Rh & 23.066 & 767.2 & 527.04 & 4.5175 & 0.35 & 0.0010 & $9.4961 \cdot 10^{-4}$ \\ 
Ti & 1345.5 & 2575 & 1221.9 & 15.945 & 0.33 & 0.0292 & $3.3414 \cdot 10^{-5}$ \\
\bottomrule
\end{tabular}
\label{tab:saturn_moons}
\end{table*}


Let $a$ and $n$ denote the semimajor axis and the mean motion associated with the osculating Saturn-moon relative orbit. They satisfy
\begin{equation}
    a^3 n^2 = G(m_1+m_2).
    \label{eq:kepler_relation}
\end{equation}
Following the mean $J_2$-perturbed elliptic formulation of Kozai ~\cite{kozai1959motion}, the corresponding mean semimajor axis $\bar{a}$ and mean motion $\bar{n}$ are written as
\begin{equation}
    \bar{a}
    =
    a
    \left[
    1
    -
    \frac{A_{\mathrm{eff}}}
    {a^2(1-e^2)^{3/2}}
    \right],
    \label{eq:abar_definition}
\end{equation}
and
\begin{equation}
    \bar{n}
    =
    n
    \left[
    1
    +
    \frac{A_{\mathrm{eff}}}
    {a^2(1-e^2)^{3/2}}
    \right],
    \label{eq:nbar_definition}
\end{equation}
where
\begin{equation}
    A_{\mathrm{eff}}
    =
    \frac{3}{2}
    \left(
    J_{2,1}R_1^2
    +
    J_{2,2}R_2^2
    \right).
    \label{eq:Aeff_definition}
\end{equation}
Here, $J_{2,i}$ and $R_i$ are the second zonal harmonic coefficient and equatorial radius of primary $i$, respectively, while the eccentricity of the Saturn-moon relative orbit is denoted by $e$.
Defining
\begin{equation}
    s = 1-e^2,
    \qquad
    q = 1+e\cos\theta,
    \label{eq:sq_definitions}
\end{equation}
the distance between the primaries is
\begin{equation}
    D(\theta)
    =
    \frac{\bar{a}(1-e^2)}{1+e\cos\theta}
    =
    \frac{\bar{a}s}{q}.
    \label{eq:D_theta}
\end{equation}
The time derivative of the true anomaly of the primary orbit is
\begin{equation}
    \dot{\theta}
    =
    \frac{\bar{n}\bar{a}^{2}\sqrt{s}}{D^2},
    \label{eq:theta_dot}
\end{equation}
whereas the apsidal precession rate induced by the mean $J_2$ perturbation is
\begin{equation}
    \dot{\omega}
    =
    \frac{nA_{\mathrm{eff}}}{a^2s^2}.
    \label{eq:omega_dot}
\end{equation}
From Eq. \eqref{udef}, the time derivative of the argument of latitude is
\begin{equation}
    \dot{u}
    =
    \dot{\omega}
    +
    \dot{\theta}.
    \label{eq:u_dot}
\end{equation}
Moreover, since $\dot{\omega}$ is constant under the mean $J_2$ approximation,
\begin{equation}
    \ddot{u}
    =
    \ddot{\theta}.
    \label{eq:u_dotdot}
\end{equation}

In the classical ER3BP, the true anomaly is commonly selected as the independent variable. In the present $J_2$-perturbed elliptic problem, however, the synodic frame rotates with $\dot{u}$ rather than with $\dot{\theta}$ alone. The argument of latitude is adopted as the independent variable (see Eq.~\eqref{udef}), and a prime ($\prime$) henceforth denotes differentiation with respect to $u$. It follows that the true anomaly evolves with respect to $u$ as
\begin{equation}
    \theta'
    =
    \frac{d\theta}{du}
    =
    \frac{\dot{\theta}}{\dot{u}}.
    \label{eq:theta_prime}
\end{equation}
Dimensional quantities are expressed in kilometers and seconds. The system is nondimensionalized using the instantaneous distance between the primaries as the length unit, $DU = D(\theta)$. The associated time unit is $TU = {1}/{\dot{u}}$, so that $dt/du=TU$. With this normalization, the distance between the primaries is constant and equal to one in $\mathcal{R}_{SP}$. 

The spacecraft state is defined as
\begin{equation}
    \mathbf{x}
    =
    \begin{bmatrix}
    \xi & \eta & \zeta & \xi' & \eta' & \zeta' & \theta
    \end{bmatrix}^{T}.
    \label{eq:j2er3bp_state}
\end{equation}
Since primes denote differentiation with respect to $u$, the quantities $\xi'$, $\eta'$, and $\zeta'$ are hereafter referred to as velocity-like components. Letting
\begin{equation}
    \xi_1=\mu,
    \qquad
    \xi_2=\mu-1,
    \label{eq:xi_primary_positions}
\end{equation}
the dimensionless distances of the spacecraft from Saturn and from the moon are
\begin{equation}
    r_1
    =
    \sqrt{
    (\xi-\xi_1)^2+\eta^2+\zeta^2
    },
    \quad
    r_2
    =
    \sqrt{
    (\xi-\xi_2)^2+\eta^2+\zeta^2
    }.
    \label{eq:r1r2}
\end{equation}
The oblateness parameters are defined as
\begin{equation}
    A_i(\theta)
    =
    J_{2,i}
    \left(
    \frac{R_i}{D(\theta)}
    \right)^2,
    \qquad
    i=1,2.
    \label{eq:Ai_theta}
\end{equation}
where $A_i$ depends on the true anomaly through the instantaneous distance $D(\theta)$. The normalized gravitational potential is \cite{salazar2021science}
\begin{equation}
    U
    =
    \frac{1-\mu}{r_1}
    \left\{
    1
    -
    \frac{A_1(\theta)}{2r_1^2}
    \left[
    3
    \left(
    \frac{\zeta}{r_1}
    \right)^2
    -
    1
    \right]
    \right\}
    +
    \frac{\mu}{r_2}
    \left\{
    1
    -
    \frac{A_2(\theta)}{2r_2^2}
    \left[
    3
    \left(
    \frac{\zeta}{r_2}
    \right)^2
    -
    1
    \right]
    \right\}.
    \label{eq:potential_j2_er3bp}
\end{equation}
The equations of motion of the third body in the barycentric synodic pulsating frame are
\begin{equation}
\begin{cases}
    \xi''
    =
    2\eta'
    +
    k_1\eta
    -
    k_1\xi'
    +
    (1-k_2)\xi
    +
    \cfrac{U_{\xi}}{c}
    +
    a_{p,\xi},
    \\[8pt]
    \eta''
    =
    -2\xi'
    -
    k_1\xi
    -
    k_1\eta'
    +
    (1-k_2)\eta
    +
    \cfrac{U_{\eta}}{c}
    +
    a_{p,\eta},
    \\[8pt]
    \zeta''
    =
    -k_1\zeta'
    -
    k_2\zeta
    +
    \cfrac{U_{\zeta}}{c}
    +
    a_{p,\zeta}.
\end{cases}
\label{eq:j2_er3bp_eom}
\end{equation}
The derivatives of the gravitational potential entering the equations of motion are
\begin{equation}
    U_{\xi}
    =
    -(1-\mu)
    \frac{\xi-\xi_1}{r_1^3}
    C_1
    -
    \mu
    \frac{\xi-\xi_2}{r_2^3}
    C_2,
    \label{eq:Uxi}
\end{equation}
\begin{equation}
    U_{\eta}
    =
    -(1-\mu)
    \frac{\eta}{r_1^3}
    C_1
    -
    \mu
    \frac{\eta}{r_2^3}
    C_2,
    \label{eq:Ueta}
\end{equation}
\begin{equation}
    U_{\zeta}
    =
    -(1-\mu)
    \frac{\zeta}{r_1^3}
    \tilde{C}_1
    -
    \mu
    \frac{\zeta}{r_2^3}
    \tilde{C}_2,
    \label{eq:Uzeta}
\end{equation}
where
\begin{equation}
    C_i
    =
    1
    -
    \frac{3A_i(\theta)}{2r_i^2}
    \left[
    5
    \left(
    \frac{\zeta}{r_i}
    \right)^2
    -
    1
    \right],
    \qquad
    i=1,2,
    \label{eq:Ci_j2_er3bp}
\end{equation}
and
\begin{equation}
    \tilde{C}_i
    =
    C_i
    +
    \frac{3A_i(\theta)}{r_i^2},
    \qquad
    i=1,2.
    \label{eq:Ctilde_j2_er3bp}
\end{equation}
The coefficient $c$ in Eq. \eqref{eq:j2_er3bp_eom} is defined as
\begin{equation}
    c(\theta)
    =
    \left(\frac{D}{a}\right)^3
    \left(\frac{\dot{u}}{n}\right)^2,
    \label{eq:c_coeff}
\end{equation}
and accounts for the fact that in the $J_2$-perturbed ER3BP the relation $\dot{u}^{2}D^{3}=G(m_1+m_2)$ does not hold, in general. The remaining two coefficients in Eq. \eqref{eq:j2_er3bp_eom} are
\begin{equation}
    k_1(\theta)
    =
    \frac{2e\sin\theta}{1+e\cos\theta}
    \theta'(1-\theta'),
    \label{eq:k1_coeff}
\end{equation}
and
\begin{equation}
    k_2(\theta)
    =
    \frac{e\cos\theta}{1+e\cos\theta}
    \left(\theta'\right)^2.
    \label{eq:k2_coeff}
\end{equation}
The vector
\begin{equation}
    \mathbf{a}_p
    =
    \begin{bmatrix}
    a_{p,\xi} & a_{p,\eta} & a_{p,\zeta}
    \end{bmatrix}^{T}
    \label{eq:ap_vector}
\end{equation}
contains the dimensionless perturbing acceleration and accounts for the point-mass gravitational action of additional Saturnian moons and the Sun. 




\noindent Let $\mathcal{P}$ denote the set of perturbing bodies. The standard gravitational parameter of perturbing body $j\in\mathcal{P}$ is $\mu_j=Gm_j$. The Saturn-centered position of the body $j$ is obtained from SPICE \cite{spicenaif} in the ECLIPJ2000 frame, denoted by superscript $E$,
\begin{equation}
    \mathbf{r}_{j}^{E}(ET),
\end{equation}
where $ET$ is the ephemeris time. This vector is then expressed in the barycentric fixed-axes frame $\mathcal{N}_B$ as
\begin{equation}
    \mathbf{r}_{j}
    =
    \underset{\mathcal{N}_B \leftarrow E}{\mathbf{R}}
    \,
    \mathbf{r}_{j}^{E}.
    \label{eq:spice_to_NB}
\end{equation}
The perturbing-body position in the $\mathcal{R}_{SP}$ frame is
\begin{equation}
    \boldsymbol{\rho}_{j}
    =
    \frac{1}{D}
    \underset{\mathcal{R}_{SP} \leftarrow \mathcal{N}_B}{\mathbf{R}}
    \left(
    \mathbf{r}_{j}
    -
    \mathbf{r}_{B}
    \right),
    \label{eq:rhoj_synodic}
\end{equation}
where $\underset{\mathcal{R}_{SP} \leftarrow \mathcal{N}_B}{\mathbf{R}}$ is the rotation matrix defined in Eq.~\eqref{eq:rotation_inertial_to_syn} and $\mathbf{r}_{B}$ is the position of the system barycenter with respect to Saturn.


\indent Defining
\begin{equation}
    \gamma_j
    =
    \frac{\mu_j}{D^3\dot{u}^2},
    \label{eq:gammaj}
\end{equation}
the dimensionless perturbing acceleration due to body $j$ is
\begin{equation}
    \mathbf{a}_j
    =
    \gamma_j
    \Bigg[
    \frac{\boldsymbol{\rho}_j-\boldsymbol{\rho}}
    {\left\|\boldsymbol{\rho}_j-\boldsymbol{\rho}\right\|^3}
    -
    (1-\mu)
    \frac{\boldsymbol{\rho}_j-\boldsymbol{\rho}_1}
    {\left\|\boldsymbol{\rho}_j-\boldsymbol{\rho}_1\right\|^3}
    -
    \mu
    \frac{\boldsymbol{\rho}_j-\boldsymbol{\rho}_2}
    {\left\|\boldsymbol{\rho}_j-\boldsymbol{\rho}_2\right\|^3}
    \Bigg],
\label{eq:third_body_direct}
\end{equation}
where $\boldsymbol{\rho}_1$ and $\boldsymbol{\rho}_2$ are the fixed positions of Saturn and the moon, and $\boldsymbol{\rho}$ is the position of the spacecraft in $\mathcal{R}_{SP}$. The first term is the direct acceleration of the spacecraft due to body $j$, while the second and third terms subtract the acceleration of the system barycenter.
The total perturbing acceleration added to Eq.~\eqref{eq:j2_er3bp_eom} is
\begin{equation}
    \mathbf{a}_p
    =
    \sum_{j\in\mathcal{P}}
    \mathbf{a}_j.
    \label{eq:total_third_body_accel}
\end{equation}
In the current formulation, this perturbation modifies only the acceleration components of the spacecraft equations. The motion of the primaries is not affected by the external-body terms. The $M_f$ model includes all the dynamical effects considered in this work. The reduced formulations introduced below are obtained by setting the orbital eccentricity and/or the additional-body acceleration to zero, as summarized in Table~\ref{tab:model_hierarchy}.

\subsection{Elliptic model \texorpdfstring{$M_e$}{Me}}
\label{subsec:elliptic_model}

The elliptic reduced model $M_e$ is obtained from $M_f$ by setting to zero the external-body acceleration,
\begin{equation}
    M_e:
    \qquad
    e\neq 0,
    \qquad
    \mathbf{a}_p=\boldsymbol 0.
    \label{eq:Me_definition}
\end{equation}
$M_e$ therefore corresponds to the $J_2$-ER3BP, retaining the elliptic relative motion and the $J_2$ contributions of both primaries. It is used in the sensitivity analysis to isolate the effect of orbital eccentricity.

\subsection{Perturbed circular model \texorpdfstring{$M_p$}{Mp}}
\label{subsec:perturbed_circular_model}

The perturbed circular model $M_p$ is obtained by setting the eccentricity to zero while retaining the external-body acceleration,
\begin{equation}
    M_p:
    \qquad
    e=0,
    \qquad
    \mathbf{a}_p
    =
    \sum_{j\in\mathcal P}
    \mathbf{a}_j.
    \label{eq:Mp_definition}
\end{equation}
In this limit, the primary separation and the coefficient $c$ are constant, while $k_1=k_2=0$ in Eq. \eqref{eq:j2_er3bp_eom}. $M_p$ is used to isolate the influence of the additional bodies on the circular $J_2$-perturbed dynamics.

\subsection{Circular reference model \texorpdfstring{$M_c$}{Mc}}
\label{subsec:circular_model}

The circular reference model $M_c$ is recovered by setting
\begin{equation}
    M_c:
    \qquad
    e=0,
    \qquad
    \mathbf{a}_p=\boldsymbol 0.
    \label{eq:Mc_definition}
\end{equation}
It corresponds to the autonomous $J_2$-CR3BP and admits the Jacobi integral and the symmetries used to compute the reference halo-orbit families and their invariant manifolds. These solutions provide the initial conditions for the sensitivity analysis and the initial guesses for the MS correction.

\begin{table}[t]
    \centering
    \caption{Hierarchy of the dynamical models considered in this work.}
    \label{tab:model_hierarchy}
    \renewcommand{\arraystretch}{1.15}
    \begin{tabular}{c|cc}
        & $\mathbf{a}_p=\mathbf{0}$
        & $\mathbf{a}_p\neq\boldsymbol{0}$ \\
        \hline
        $e=0$
        & $M_c$
        & $M_p$ \\
        $e\neq0$
        & $M_e$
        & $M_f$
    \end{tabular}
\end{table}

\section{Reference solutions in the \texorpdfstring{$J_2$}{J\textunderscore 2}-CR3BP}
\label{subsec:reference_j2cr3bp} 

The reference solutions used in this work are generated in the $M_c$ model. The reference halo orbits are the $J_2$-perturbed counterparts of the classical CR3BP ones, computed in $M_c$ by retaining the $J_2$ contributions of both primaries. They are organized into families around the collinear libration points $L_1$ and $L_2$ and parameterized by the Jacobi constant \cite{pozzi2026low}. Initial guesses from the unperturbed CR3BP are corrected in $M_c$ by enforcing $xz$-plane symmetry and periodicity through a differential-correction scheme~\cite{connor1984three}. Then, continuation is used to construct the Northern and Southern branches of each family, hereafter denoted by NL1, SL1, NL2, and SL2.

\begin{figure}[h]
    \centering
    \includegraphics[width=0.5\textwidth]{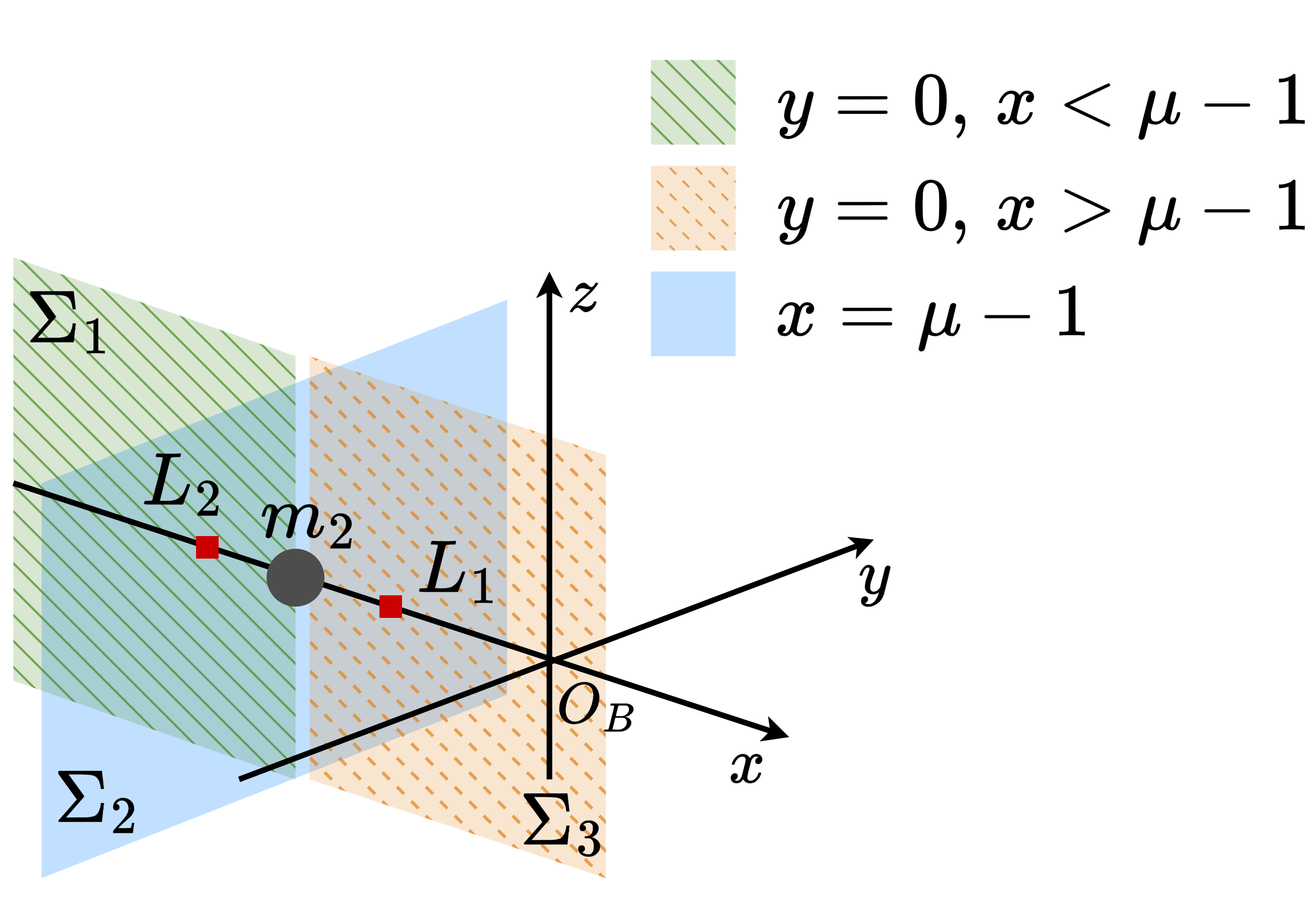}
    \caption{Representation of the Poincaré sections used in the analysis.}
    \label{fig:poincaresections}
\end{figure}

The stable and unstable HIMs associated with the halo orbits are used to identify reference low-energy connections. HIMs are computed and numerically propagated using established methods (see \cite{parker2012practical}). Points sampled along the halo are displaced by $10^{-6}$ in normalized units along the direction of the eigenvectors of the monodromy matrix, and subsequently propagated forward or backward to generate the unstable and stable manifold branches, respectively~\cite{parker2012practical}. The HIMs are analyzed through their intersections with selected Poincaré sections in the synodic frame $\mathcal{R}_{S}$. For homoclinic and heteroclinic connections associated with the same libration-point region, two sections are employed:
\begin{equation}
    \Sigma_1:\ y=0,\quad x<\mu-1,
    \qquad
    \Sigma_3:\ y=0,\quad x>\mu-1.
    \label{eq:sigma_13}
\end{equation}
Section $\Sigma_1$ is used for connections departing from and returning to orbits around $L_1$, whereas $\Sigma_3$ serves the analogous purpose for connections in the $L_2$ region. For heteroclinic transfers between the $L_1$ and $L_2$ regions, the plane
\begin{equation}
    \Sigma_2:\ x=\mu-1
    \label{eq:sigma_2}
\end{equation}
is adopted. This plane is orthogonal to the $x$-axis and passes through the center of the moon of interest. The geometry of the three sections is illustrated in Fig.~\ref{fig:poincaresections}. 

A connection candidate is identified when an unstable-manifold and a stable-manifold state reach the same $\Sigma$ with a mismatch below the prescribed threshold. The mismatch is evaluated in both position and velocity, and candidates with position and velocity mismatches below 10 km and 10 m/s, respectively, are retained. These thresholds are intentionally relaxed, because the objective is to identify geometrically meaningful reference candidates. The mismatch is corrected in $M_f$ through the MS procedure described in Section~\ref{sec:generation_science_orbits}. Based on the observational-performance assessment reported in previous studies~\cite{pozzi2026low}, the present work focuses solely on heteroclinic connections, which provide more favorable surface-coverage characteristics than the homoclinic loops.

\begin{figure}[h]
    \centering
    \includegraphics[width=0.7\textwidth]{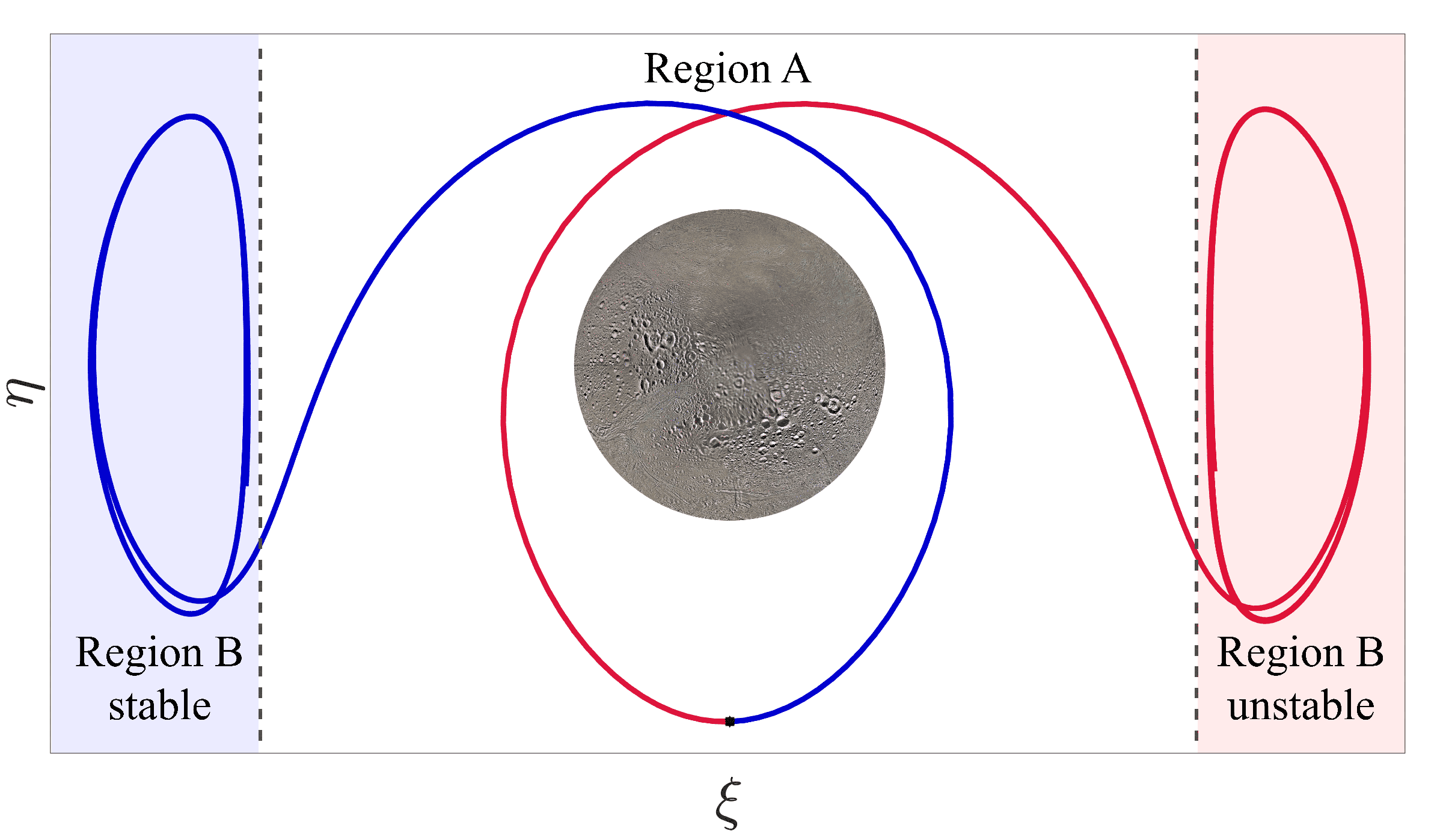}
    \caption{Representative heteroclinic connection in $M_c$ for the Saturn-Enceladus system.}
    \label{fig:region_ab_decomposition}
\end{figure}

Four representative classes of heteroclinic connection candidates are considered:
\begin{itemize}[nosep, leftmargin=*]
    \item Type~A: NL1 to NL2;
    \item Type~B: NL1 to SL2;
    \item Type~C: SL2 to NL2;
    \item Type~D: NL1 to SL1.
\end{itemize}
Due to the geometric characteristics of the HIMs, Type A trajectories are identified at the second intersection of the manifolds with $\Sigma_2$, whereas Type B are identified at the first intersection with the same plane. Types C and D are obtained from the first intersection with $\Sigma_3$ and $\Sigma_1$, respectively. The corresponding inverse transfers are also computed but are not reported separately, owing to the symmetry of the $J_2$-CR3BP reference model. 
Figure~\ref{fig:region_ab_decomposition} shows a representative heteroclinic connection computed in $M_c$. The partitioning of the trajectory into Regions~A and~B is introduced for the MS formulation described in Section~\ref{sec:generation_science_orbits}.


\section{Perturbation analysis approach} 
\label{sec:perturbation_sensitivity}

To assess which perturbations should be included in the complete model $M_f$, a sensitivity analysis is conducted using the reference halo families generated in the $M_c$ model. Since the reference solutions already include the $J_2$ contribution of the primaries, the objective is to isolate the effect of: (i) the elliptic motion of the Saturn-moon system, and (ii) the gravitational action of other massive bodies. The purpose is to quantify the deviations that arise when initial conditions from the $J_2$-CR3BP halo orbits are propagated in models including additional dynamical effects. 
For each test case, the same reference halo initial condition is propagated without correction in $M_c$, $M_e$, and $M_p$ over prescribed time intervals. The resulting deviations quantify the sensitivity of the $M_c$ reference trajectories to each perturbation class.
Model $M_f$ is not considered in this preliminary comparison, since it includes both effects simultaneously.

For each Saturn--moon system, one representative halo orbit is selected from each of the NL1 and NL2 families computed in Section~\ref{subsec:reference_j2cr3bp}. The halo orbit families and their Jacobi constant are defined as in the reference $J_2$-CR3BP work~\cite{pozzi2026low}. Within each family, the selected member is the one whose Jacobi constant is closest to the average of the values associated with the sampled family members. The sensitivity analysis is restricted to representative northern halo orbits. Since the symmetry axes of both primaries are assumed perpendicular to the orbital plane, $M_c$ and $M_e$ are invariant under reflection across this plane. Reflected northern and southern initial conditions therefore yield identical norm-based deviation metrics for the same initial true anomaly $\theta_0$ and propagation interval. The northern representatives are also used for the $M_p$ comparisons to maintain a common test set, although the ephemeris-based external-body perturbations can break this symmetry.


Before propagation, the selected $M_c$ initial state is expressed in barycentric synodic pulsating coordinates adopted for the comparison. Then, the same six spacecraft state components are used to initialize the propagation in $M_c$ and in the selected perturbed model. In the $M_e$ model, the true anomaly $\theta$ is included as an additional state component, with $\theta_0$ defining the initial relative phase of the Saturn-moon system. The analysis is repeated for twelve initial true anomalies uniformly spaced,
\begin{equation}\label{iniconfig}
    \theta_0 = k\times 30^\circ,
    \quad
    k=0, \, 1\ldots,11.
\end{equation}
This makes it possible to quantify how the resulting trajectory deviation depends on the initial orbital configuration of the system.

Each trajectory is propagated over the physical-time intervals
\begin{equation}
    \Delta t_N = N T_{sys},
    \qquad
    N \in \{1,5,10\},
    \label{eq:sensitivity_time_horizons}
\end{equation}
where $T_{sys}$ is the mean orbital period of the Saturn-moon system. At the end of each interval, the state propagated in $M_e$ or $M_p$ is compared with the $M_c$ reference state evaluated at the same elapsed physical time.

The comparison is performed in the barycentric synodic pulsating frame. In this frame, the  primaries remain fixed in dimensionless coordinates, so the comparison emphasizes changes in the spacecraft geometry relative to the Saturn-moon system rather than the variation of the primary separation itself.

Let $\boldsymbol{\rho}_{c}$ denote the spacecraft position in the
reference model $M_c$, and $\boldsymbol{\rho}_{i}(t)$ the
corresponding position in model $M_i$, with $i\in\{e,p\}$. The dimensionless position and velocity-like deviations are
\begin{equation}
    \Delta\boldsymbol{\rho}_{i}
    =
    \boldsymbol{\rho}_{i}
    -
    \boldsymbol{\rho}_{c},
    \qquad
    \Delta\boldsymbol{\rho}'_{i}
    =
    \boldsymbol{\rho}'_{i}
    -
    \boldsymbol{\rho}'_{c}.
    \label{eq:pulsating_deviation}
\end{equation}
These differences are expressed in dimensional reference units as
\begin{equation}
    d_{r,i}^{km}
    =
    D_0
    \left\|
    \Delta\boldsymbol{\rho}_{i}
    \right\|,
    \qquad
    d_{v,i}^{m/s}
    =
    \,D_0\dot{u}_0
    \left\|
    \Delta\boldsymbol{\rho}'_{i}
    \right\| 10^3,
    \label{eq:sensitivity_metrics}
\end{equation}
where $D_0=D(\theta_0)$ and $\dot{u}_0=\dot{u}(\theta_0)$ are the reference distance and angular-rate scales of the selected system, and are evaluated at the initial phase of the corresponding propagation.
The deviation metrics are evaluated at the prescribed time $\Delta t_N$ only if the trajectory reaches it without impacting the target moon. If an impact occurs before $\Delta t_N$, it is recorded as a separate outcome, and the corresponding endpoint is excluded from the comparisons.

\section{Generation of science orbits via MS} 
\label{sec:generation_science_orbits}

The $J_2$-CR3BP trajectories provide the initial guess for the construction of bounded orbits and low-energy connections in the refined dynamical model. In the ER3BP, periodic orbits are not generally preserved, except when they are resonant with the orbit of the primaries. Therefore, the bounded trajectories in the $J_2$-ER3BP sought in this work are halo-like solutions over a finite time interval.
To transition the $M_c$ reference solutions into the target model, an MS correction method is applied. 
The method corrects the spacecraft states at a set of intermediate nodes while enforcing continuity between consecutive propagated arcs. The same correction framework is used for both applications considered in this work: halo-like bounded orbits and heteroclinic connections. These two cases differ only in the topology of the shooting mesh, which is described in the following.



As described in Section~\ref{subsec:reference_j2cr3bp}, the $J_2$-CR3BP trajectories serve as initial guesses for the generation of their counterparts in the $J_2$-ER3BP augmented with additional-body perturbations. The multiple-shooting mesh is constructed by sampling the reference solution at a finite number of nodes. In the target model, however, the propagation of each segment from these nodes does not generally connect to the following node. Therefore, the purpose of the correction is to modify the node states so that the propagated arc endpoints satisfy continuity conditions.

\begin{figure}[t]
    \centering
    \includegraphics[width=0.8\textwidth]{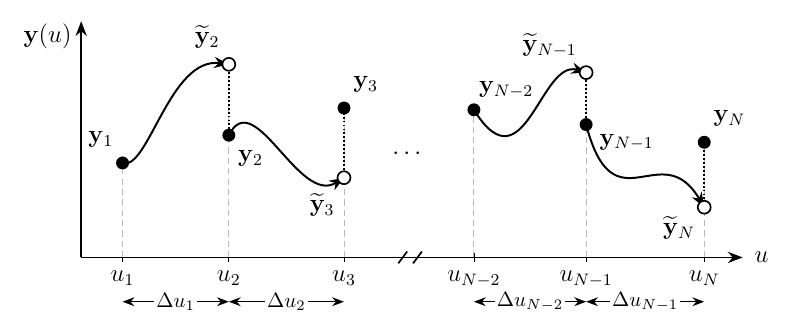}
    \caption{Schematic representation of the fixed-arc multiple-shooting discretization.}
    \label{fig:multiple_shooting}
\end{figure}

Let $\mathbf{y}_i$ denote the six spacecraft state components at the $i$th shooting node,
\begin{equation}
    \mathbf{y}_i
    =
    \begin{bmatrix}
    \xi_i & \eta_i & \zeta_i & \xi_i' & \eta_i' & \zeta_i'
    \end{bmatrix}^{T}.
    \label{eq:shooting_node_state}
\end{equation}
The node is located at the independent-variable value $u_i$, and the interval to the following node is denoted by
\begin{equation}
    \Delta u_i = u_{i+1}-u_i.
\end{equation}
The values $u_i$ and $\Delta u_i$ are fixed during the correction. Thus, the present formulation is a fixed-arc MS method: only the spacecraft state components at the nodes are corrected, while the propagation intervals remain prescribed. Starting from node $\mathbf{y}_i$, the state is propagated in the target dynamics over the interval $\Delta u_i$, yielding the propagated endpoint $\widetilde{\mathbf{y}}_{i+1}$. The corresponding defect is the mismatch between $\widetilde{\mathbf{y}}_{i+1}$ and the following shooting node $\mathbf{y}_{i+1}$, as illustrated in Fig.~\ref{fig:multiple_shooting}.

\subsection{Shooting-mesh topologies}

The fixed-arc MS formulation is applied to the two classes of trajectories considered in this work, halo-like bounded orbits and heteroclinic connections, using a different shooting-mesh topology for each of them.


For halo-like bounded trajectories: 
\begin{itemize} 
\item the selected $M_c$ reference halo is sampled at prescribed values of $u$ to initialize a single open mesh; \item the first node is constrained to lie on $\eta=0$, whereas the final state is not required to coincide with the initial one; 
\item the node states are corrected to enforce state continuity between consecutive arcs, while the boundedness constraints introduced below require the section crossings to remain within prescribed neighborhoods of the corresponding $M_c$ reference-halo crossings over the selected time interval.
\end{itemize}

For heteroclinic connections: 
\begin{itemize} 
\item the stable- and unstable-manifold branches of the $M_c$ reference connection, together with the corresponding halo-side portions, are sampled to initialize the stable- and unstable-side meshes;
\item the two nearby reference states on the connection section $\Sigma$ are replaced by one common state, initialized by averaging the two states at the section. The use of a single shared state enforces continuity between the two sides at $\Sigma$ by construction.
\item from this state, the unstable-side mesh is propagated backward in $u$ toward the departure halo, whereas the stable-side mesh is propagated forward toward the arrival halo; 
\item Region~A consists of the unstable-manifold arc from its starting
point to $\Sigma$, followed by the stable-manifold
arc from $\Sigma$ to the point near the arrival halo from which that branch is generated. 
Region~B comprises the two halo-side extensions preceding and following
Region~A. The boundedness constraints are applied only in Region~B
(see Fig.~\ref{fig:region_ab_decomposition}).
\end{itemize}


\subsection{Continuity residuals}

For each arc, the propagated endpoint $\widetilde{\mathbf{y}}_{i+1}$ is compared with the following node $\mathbf{y}_{i+1}$. Splitting the state into position and velocity components gives
\begin{equation}
    \Delta\mathbf{r}_i
    =
    \widetilde{\mathbf{r}}_{i+1}
    -
    \mathbf{r}_{i+1},
    \qquad
    \Delta\mathbf{v}_i
    =
    \widetilde{\mathbf{v}}_{i+1}
    -
    \mathbf{v}_{i+1}.
    \label{eq:ms_continuity_jump}
\end{equation}
The scaled continuity residuals are
\begin{equation}
    \mathbf{\Psi}_{r,i}
    =
    \frac{\Delta\mathbf{r}_i}{\ell_r},
    \qquad
    \mathbf{\Psi}_{v,i}
    =
    \frac{\Delta\mathbf{v}_i}{\ell_v}.
    \label{eq:ms_continuity_residual}
\end{equation}
The scales \(\ell_r,\ell_v\) are chosen so that a position mismatch of $1~\mathrm{km}$ and a velocity mismatch of $1~\mathrm{m/s}$ generate residuals of comparable order.

\subsection{Poincaré boundedness residuals}


The boundedness of the corrected halo-like orbits is imposed through disk constraints on the Poincaré section $\eta=0$. The disk centers are obtained from the $M_c$ reference halo, expressed in the same barycentric synodic pulsating coordinates used for the correction. The reference halo crosses this section twice per period, once with $\eta'>0$ and once with $\eta'<0$. The coordinates of its $k^{th}$ crossing are denoted by $(\xi_{h,k},\zeta_{h,k})$.
For the corresponding crossing $(\xi_k,\zeta_k)$ of the trajectory corrected in $M_f$, the squared distance from the reference disk center is
\begin{equation}
    d_k^2
    =
    \left(\xi_k-\xi_{h,k}\right)^2
    +
    \left(\zeta_k-\zeta_{h,k}\right)^2.
    \label{eq:poincare_disk_distance}
\end{equation}
The requirement that the $k$th crossing lie inside a disk of radius
$\rho_{\max}$, i.e., $d_k^2\leq\rho_{\max}^2$, is imposed by introducing a slack variable $s_k$, such that
\begin{equation}
    d_k^2+s_k^2-\rho_{\max}^2=0.
    \label{eq:poincare_disk_slack}
\end{equation}
The corresponding scaled residual is
\begin{equation}
    \Psi_{P,k}
    =
    \frac{\left(
    d_k^2+s_k^2-\rho_{\max}^2
    \right)}{\rho_{\max}^2}.
    \label{eq:poincare_residual}
\end{equation}

\begin{figure}[h]
    \centering
    \includegraphics[width=0.5\textwidth]{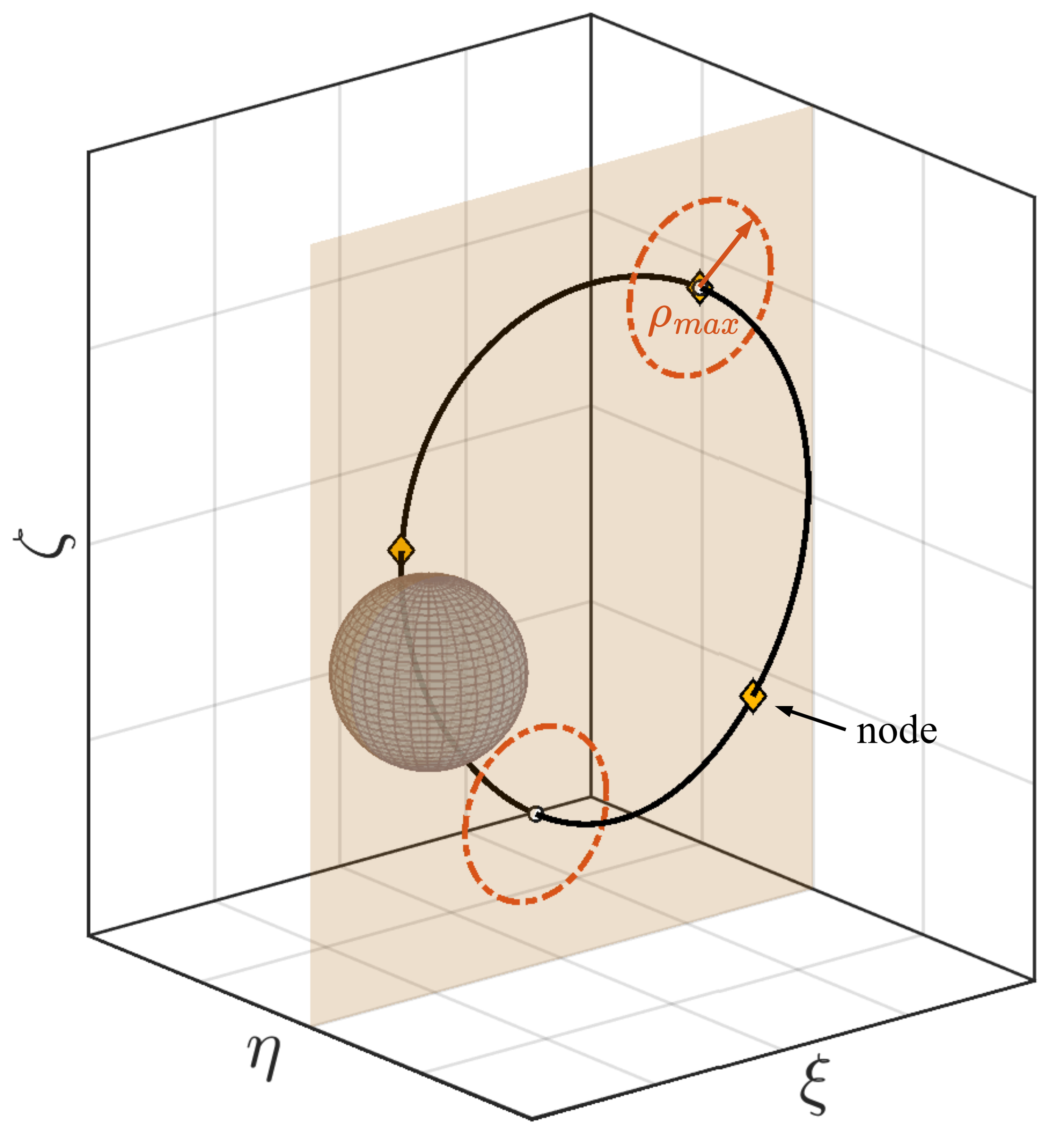}
    \caption{Schematic representation of initial nodes and Poincaré boundedness disks around the reference halo crossings. Not to scale.}
    \label{fig:poincare_disk_scheme}
\end{figure}
Note that this condition does not force the corrected crossing to coincide with the reference halo. It only requires the crossing to remain within a prescribed neighborhood of the reference motion. For halo-like bounded orbits, the disk constraints are imposed at every crossing of the $(\xi,\zeta)$-plane. For heteroclinic connections, the same constraints are applied only to the crossings occurring within the departure- and arrival-side segments (Regions~B).

\subsection{Parameter set}
The vector of unknown quantities $\mathbf{z}$ contains the free spacecraft state components of the shooting nodes and the slack variables associated with the Poincaré disk constraints. For the bounded-orbit problem, the first node is constrained to lie on $\eta=0$, so only five of its state components are free. The remaining nodes use all six components. In compact form,
\begin{equation}
    \mathbf{z}
    =
    \begin{bmatrix}
    \mathbf{q}_1^T &
    \mathbf{y}_2^T &
    \dots &
    \mathbf{y}_{N}^T &
    \mathbf{s}^T
    \end{bmatrix}^T,
    \qquad
    \eta_1=0,
    \label{eq:ms_unknown_bounded}
\end{equation}
where $\mathbf{q}_1$ collects the free components of the first node and $\mathbf{s}$ denotes the slack variables.

For the heteroclinic connection problem, the vector $\mathbf{z}$ contains the state components of the shared Poincaré node, the remaining stable-side and unstable-side node variables, and the corresponding slack variables:
\begin{equation}
    \mathbf{z}
    =
    \begin{bmatrix}
    \mathbf{q}_P^T &
    \mathbf{y}_{U,2}^T &
    \dots &
    \mathbf{y}_{U,N_U}^T &
    \mathbf{y}_{S,2}^T &
    \dots &
    \mathbf{y}_{S,N_S}^T &
    \mathbf{s}_{U}^T &
    \mathbf{s}_{S}^T
    \end{bmatrix}^T.
    \label{eq:ms_unknown_connection}
\end{equation}
Here, the subscripts $U$ and $S$ refer to the unstable- and stable-side arcs, respectively. The vector $\mathbf{q}_P$ contains the free state components of the shared Poincaré node. The coordinate defining the selected section $\Sigma$ is held fixed and is therefore excluded from $\mathbf{q}_P$.

The residuals are collected in the nonlinear system
\begin{equation}
    \boldsymbol{\Psi}(\mathbf{z})
    =
    \begin{bmatrix}
    \boldsymbol{\Psi}_{\mathrm{cont}} \\
    \boldsymbol{\Psi}_{P}
    \end{bmatrix}
    =
    \mathbf{0},
    \label{eq:ms_full_residual}
\end{equation}
where $\boldsymbol{\Psi}_{\mathrm{cont}}$ contains the continuity residuals and $\boldsymbol{\Psi}_{P}$ contains the Poincaré disk residuals. The system is solved using a damped Newton-like scheme
\cite{deuflhard1974modified}.
The update is accepted only if it reduces the norm of the scaled physical residual vector. Convergence is declared when this norm falls below the prescribed tolerance, whose value is specified in Section~\ref{subsec:ms_results}.

\section{Results: perturbation analysis}
\label{subsec:pert_sens_results}
This section presents the results of the sensitivity analysis described in Section~\ref{sec:perturbation_sensitivity}. Comparisons against $M_c$ assess separately the effects introduced by $M_e$ and $M_p$. Of the 190 propagations in $M_e$ and $M_p$, 35 impact the target moon. Impacts are treated as distinct outcomes, and subsequent endpoints are excluded from the comparisons.
The $M_e$ propagations identify the eccentricity of the Saturn--moon relative orbit as a significant source of deviation from the $J_2$-CR3BP reference motion. The magnitude of this effect depends on the target-moon orbital eccentricity, the halo family, the propagation interval, and the initial true anomaly $\theta_0$.

\begin{table*}[t]
\caption{Orders of magnitude of the deviations induced by eccentricity and by external bodies for $N=1$ and $\theta_0=0^\circ$. The symbol $\mathrm{I}$ indicates that the trajectory impacts the target moon before the end of the propagation interval.}
\centering
\small
\begin{tabular}{@{}llcclcccc@{}}
\toprule
System & Family
& \multicolumn{2}{c}{Eccentricity}
& \multicolumn{3}{c}{Strongest external perturbing body}
& \multicolumn{2}{c}{All external perturbing bodies} \\
\cmidrule(lr){3-4}
\cmidrule(lr){5-7}
\cmidrule(l){8-9}
& &
$d_r$ [km] & $d_v$ [m/s]
& Body & $d_r$ [km] & $d_v$ [m/s]
& $d_r$ [km] & $d_v$ [m/s] \\
\midrule
SMi & NL1 & $10^{4}$ & $10^{2}$ & Tethys    & $10^{3}$ & $10^{2}$ & $10^{3}$ & $10^{2}$ \\
SMi & NL2 & $10^{4}$ & $10^{2}$ & Tethys    & $10^{3}$ & $10^{2}$ & $10^{3}$ & $10^{2}$ \\
SEn & NL1 & $10^{3}$ & $10^{2}$ & Tethys    & $10^{3}$ & $10^{2}$ & $10^{3}$ & $10^{2}$ \\
SEn & NL2 & $10^{2}$ & $10^{1}$ & Tethys & $10^{3}$ & $10^{2}$ & $10^{3}$ & $10^{2}$ \\
STe & NL1 & $10^{0}$ & $10^{-1}$ & Enceladus & $10^{4}$ & $10^{2}$ & $10^{4}$ & $10^{2}$ \\
STe & NL2 & $10^{3}$ & $10^{2}$ & Enceladus & $10^{3}$ & $10^{2}$ & $10^{3}$ & $10^{2}$ \\
SDi & NL1 & $10^{4}$ & $10^{2}$ & Tethys    & $10^{4}$ & $10^{2}$ & $10^{3}$ & $10^{2}$ \\
SDi & NL2 & $10^{3}$ & $10^{2}$ & Titan     & $10^{3}$ & $10^{2}$ & $\mathrm{I}$ & $\mathrm{I}$ \\
SRh & NL1 & $10^{4}$ & $10^{2}$ & Dione     & $10^{4}$ & $10^{2}$ & $10^{4}$ & $10^{2}$ \\
SRh & NL2 & $10^{4}$ & $10^{2}$ & Titan     & $10^{4}$ & $10^{2}$ & $10^{4}$ & $10^{2}$ \\
\bottomrule
\end{tabular}
\label{tab:one_period_sensitivity}
\end{table*}

Table~\ref{tab:one_period_sensitivity} reports the orders of magnitude of the position and velocity deviations at $N=1$ for $\theta_0=0^\circ$. For both Mimas references, elliptic primary motion produces position deviations of order $10^4$~km and velocity-like deviations of order $10^2$~m/s. For Tethys, the corresponding deviations are significantly smaller, consistent with its low orbital eccentricity.
These results highlight the influence of elliptic primary motion on the reference halo trajectories and support its inclusion in the refined dynamical model. 

 





Table~\ref{tab:phase_horizon_summary} presents the dependence on initial true anomaly and propagation duration for three representative halos. Twelve initial $\theta_0$ values are tested (see Eq. \eqref{iniconfig}), $n$ represents the trajectories that have completed the interval without impacting the target moon. Only these $n$ trajectories are used to compute the minimum and maximum deviations.
For Rhea NL1, the position deviation after one system period ranges from approximately $9.4\times10^2$ to $4.1\times10^4$~km as $\theta_0$ varies. A comparison restricted to $\theta_0=0^\circ$ therefore does not capture the full sensitivity of this reference orbit to elliptic primary motion. Some trajectories also impact between the comparison times. 

\begin{table*}[t]
\centering
\small
\caption{Orders of magnitude of the $M_e$ deviations for selected
halos at $N=1,5,10$.}
\label{tab:phase_horizon_summary}
\begin{tabular}{@{}lcccccc@{}}
\toprule
Halo & $N$ & $n$
& \multicolumn{2}{c}{$d_r$ [km]}
& \multicolumn{2}{c}{$d_v$ [m/s]} \\
\cmidrule(lr){4-5}\cmidrule(l){6-7}
 & & & Minimum & Maximum & Minimum & Maximum \\
\midrule
SMi NL1
 & $1$  & $7$ & $10^{3}$ & $10^{4}$ & $10^{2}$ & $10^{2}$ \\
 & $5$  & $7$ & $10^{4}$ & $10^{5}$ & $10^{2}$ & $10^{2}$ \\
 & $10$ & $7$ & $10^{5}$ & $10^{5}$ & $10^{2}$ & $10^{2}$ \\
\addlinespace
SEn NL2
 & $1$  & $6$ & $10^{3}$ & $10^{4}$ & $10^{2}$ & $10^{2}$ \\
 & $5$  & $6$ & $10^{5}$ & $10^{5}$ & $10^{2}$ & $10^{2}$ \\
 & $10$ & $6$ & $10^{5}$ & $10^{5}$ & $10^{1}$ & $10^{2}$ \\
\addlinespace
SRh NL1
 & $1$  & $12$ & $10^{2}$ & $10^{4}$ & $10^{1}$ & $10^{2}$ \\
 & $5$  & $12$ & $10^{5}$ & $10^{5}$ & $10^{2}$ & $10^{3}$ \\
 & $10$ & $12$ & $10^{5}$ & $10^{6}$ & $10^{2}$ & $10^{3}$ \\
\bottomrule
\end{tabular}
\end{table*}


The propagation with additional-body perturbations shows that the gravitational action of external bodies can also produce non-marginal deviations from the reference trajectory. Table~\ref{tab:one_period_sensitivity} reports the individual body producing the largest position deviation for each halo, together with its corresponding position and velocity deviations. For both Mimas references and Enceladus NL1, eccentric primary motion produces larger deviations in both metrics than any individual external body. For Dione, the ordering depends on the metric: eccentricity produces the larger position deviation, whereas the largest individual-body velocity deviation exceeds the eccentricity-induced value. For Tethys and Rhea, the largest individual-body responses exceed the eccentricity-induced deviations. For Tethys, this behavior is consistent with its very small orbital eccentricity. Enceladus produces the largest position deviation for both Tethys references, while the corresponding bodies for Rhea are Dione for NL1 and Titan for NL2. The strongest individual perturber depends on the system and on the propagation interval. The results reported in Table~\ref{tab:one_period_sensitivity} correspond to the specified SPICE epoch 1 January 2045. Additional checks performed at different epochs led to the same qualitative conclusion: although the dominant perturber may vary with the relative moon geometry, the additional-body contribution remains important for the low-eccentricity and outer-moon cases. 

The relative importance of elliptic primary motion and external-body gravity also changes with propagation duration. For Enceladus, the all-body position deviation is smaller than every completed $M_e$ case at $N=1$, but larger than every completed $M_e$ case at $N=5$. 
Moreover, including all external bodies does not necessarily produce a larger deviation than including one body alone. For Rhea NL2 at $N=1$, the velocity-like deviation is approximately $577$~m/s with Titan alone and $225$~m/s with all selected bodies. The perturbing accelerations act simultaneously and may partially compensate, while the resulting trajectory deviations evolve through the nonlinear dynamics.

These results identify both elliptic primary motion and external-body gravity as relevant sources of departure from the reference $M_c$ trajectories and support retaining both perturbation classes in $M_f$. Additional phase and external-body results are reported in ~\ref{app:perturbation_sensitivity}.

\section{Results: halo orbits and connections in the enhanced dynamical model}
\label{subsec:ms_results}
To assess the capability of the proposed MS algorithm, representative test cases are analyzed. The results are presented separately for halo-like bounded trajectories and low-energy connections. All ephemeris-dependent corrections reported in this section are initialized at the same reference epoch, $\text{1 January 2045}$, which defines the relative configuration of the external perturbing bodies. Since these positions vary with epoch, the reported trajectories correspond to the selected initial geometry and should not be interpreted as epoch-independent solutions. 

An MS solution is considered converged when the final scaled residual satisfies $\left\| \boldsymbol{\Psi} \right\| < 10^{-6}$~\cite{folta2022astrodynamics}, and the propagated trajectory exhibits all prescribed crossings of the Poincar\'e section. In addition, each crossing must lie within the corresponding boundedness disk defined in Section~\ref{sec:generation_science_orbits}.
The position and velocity continuity defects are scaled such that position and velocity mismatches contribute comparably to the overall residual. 
The accuracy of each corrected solution is also assessed through the cumulative dimensional continuity defects. Using the arc defects defined in Eq.~\eqref{eq:ms_continuity_jump}, these quantities are computed as
\begingroup
\small
\begin{equation}
    \Delta r_{\mathrm{tot}}
    =
    \sum_{i=1}^{N_{\mathrm{a}}}
    \left\|
    \Delta\mathbf{r}_i
    \right\|,
    \qquad
    \Delta v_{\mathrm{tot}}
    =
    \sum_{i=1}^{N_{\mathrm{a}}}
    \left\|
    \Delta\mathbf{v}_i
    \right\|,
    \label{eq:cumulative_continuity_errors}
\end{equation}
\endgroup
where $N_{\mathrm{a}}$ is the total number of propagated arcs. The results are presented separately for the halo-like bounded trajectories and for the corrected low-energy connections.

\subsection{Halo-like bounded orbits}
\label{subsec:bounded_orbit_results}

As a first application, the MS formulation is used to transition the $M_c$ halo orbits to $M_f$ for all five ILM systems and the four families NL1, SL1, NL2, and SL2. The shooting mesh is initialized by sampling the reference halo at the apolune and at two symmetrically placed intermediate states. The examples reported here span $20$ reference-halo periods, over which the correction seeks a continuous halo-like trajectory satisfying the prescribed Poincar\'e boundedness constraints.

\begin{figure*}[t]
    \centering

    \begin{subfigure}[t]{0.4\textwidth}
        \centering
        \includegraphics[width=\textwidth]{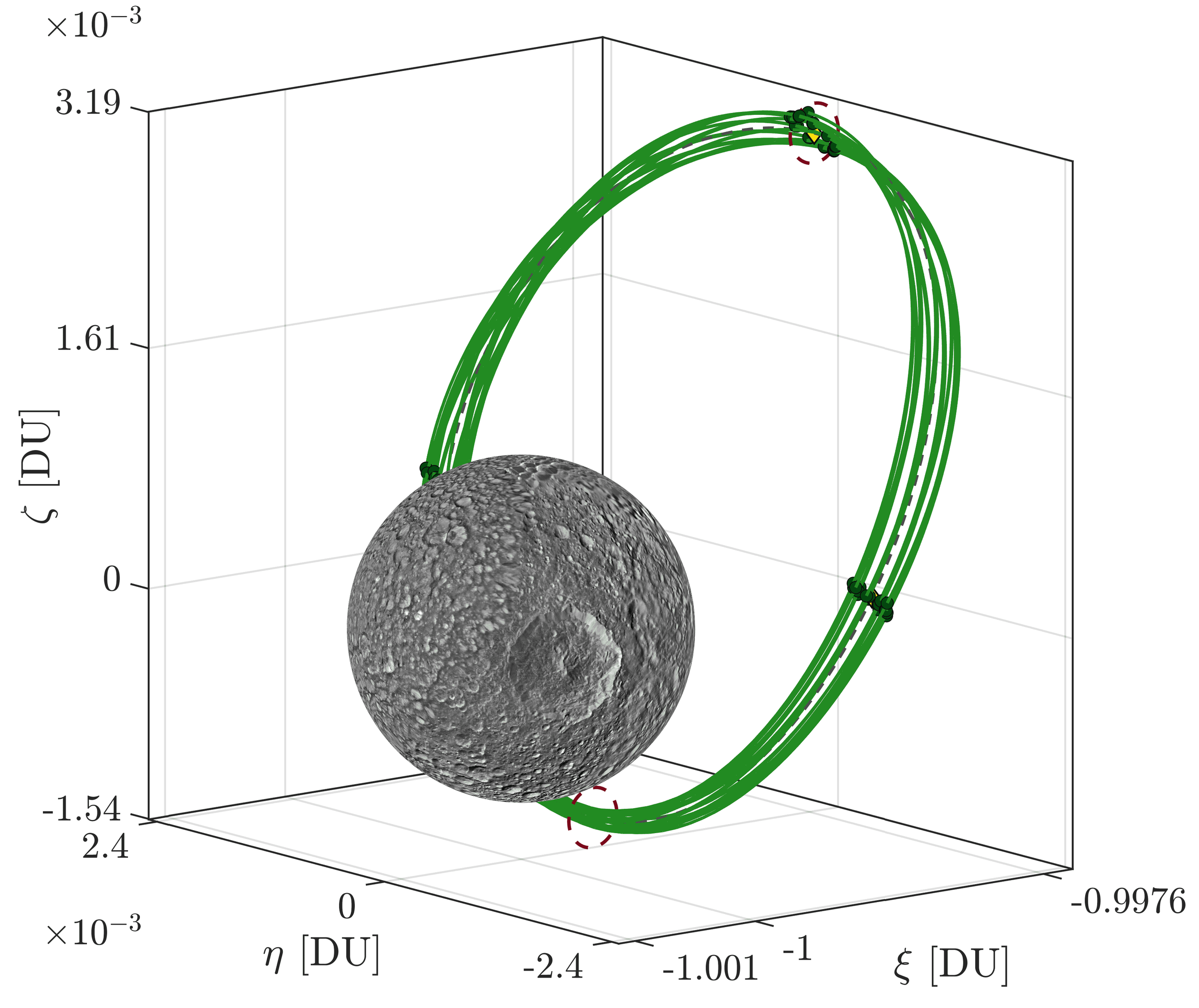}
        \caption{Corrected halo-like bounded trajectory around $L_1$.}
        \label{fig:mimas_corrected_L1}
    \end{subfigure}
    \begin{subfigure}[t]{0.4\textwidth}
        \centering
        \includegraphics[width=\textwidth]{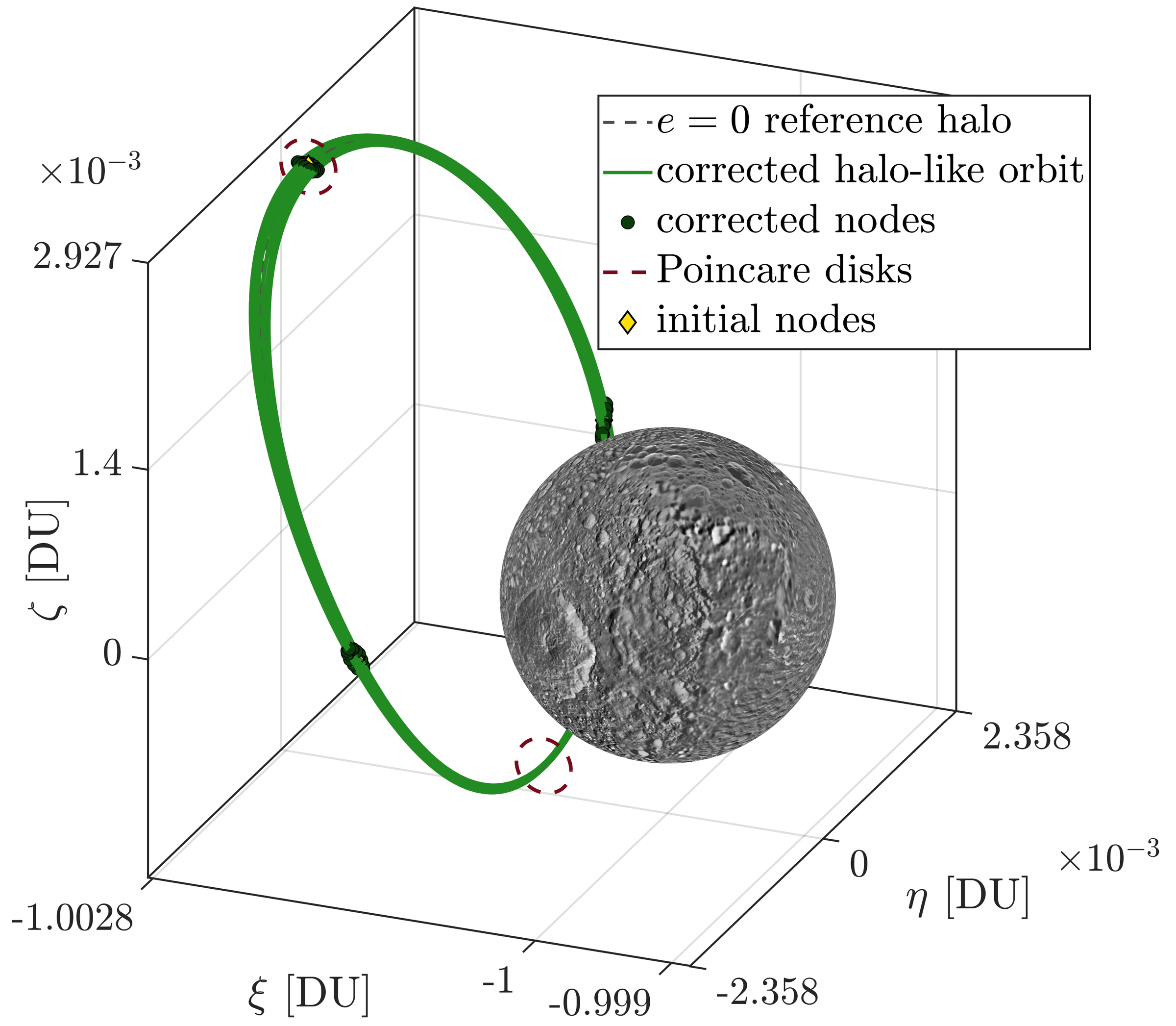}
        \caption{Corrected halo-like bounded trajectory around $L_2$.}
        \label{fig:mimas_corrected_L2}
    \end{subfigure}

    \caption{Representative halo-like bounded trajectories corrected in the refined dynamical model for the Saturn-Mimas system (shown in the barycentric synodic pulsating frame).}
    \label{fig:mimas_corrected_bounded_orbits}
\end{figure*}

The MS procedure converges for every tested system, family, and reference trajectory. Table~\ref{tab:bounded_orbit_results} summarizes representative NL1 and NL2 results for each Saturn--moon system. Here, $N_T$ denotes the number of reference-halo periods considered, $N_{\mathrm{it}}$ the number of Newton iterations required for convergence, and $\rho_{\max}$ the radius of the boundedness disks. Figures~\ref{fig:mimas_corrected_L1} and \ref{fig:mimas_corrected_L2} show the corrected Mimas NL1 and NL2 trajectories in the barycentric synodic pulsating frame. Mimas is selected to illustrate the correction because it has the largest orbital eccentricity among the moons considered. Table~\ref{tab:bounded_orbit_results} shows that the representative NL1 and NL2 solutions converge in $2$--$11$ Newton iterations. The final scaled residual norms range from $9.975\times10^{-9}$ to $6.936\times10^{-7}$, satisfying the prescribed convergence threshold in every reported case. The cumulative position and velocity continuity defects do not exceed $1$~mm and $1$~mm/s, respectively, confirming the numerical continuity of the corrected arcs. The marginal defects obtained satisfy the continuity requirements for operational trajectory design~\cite{folta2022astrodynamics}.

All expected Poincar\'e crossings remain within the prescribed disks, whose radii range from $40$~km for Mimas to $100$~km for Rhea. These radii were selected as a trade-off between proximity to the reference halo and the convergence speed of the MS correction. 
Allowing the corrected trajectory to cross the section anywhere within the prescribed disks gives the MS algorithm greater flexibility to accommodate the perturbed dynamics, facilitating convergence. The objective is to preserve the observational properties that make the trajectories suitable as science orbits, without requiring exact reproduction of the strictly periodic halo geometry. The retention of these properties, including surface coverage and polar access, is assessed in Section~\ref{subsec:mission_relevant_assessment}.
The correction satisfies both the continuity and boundedness requirements over the complete selected time interval. Other observation durations can be addressed by adapting the shooting mesh and repeating the correction over the required interval.

\begin{table*}[t]

\caption{Multiple-shooting results for representative corrected halo-like orbits.}

\centering

\small

\begin{tabular}{@{}lcccccccc@{}}

\toprule

System & Family & $\theta_0$ [degree] & $N_T$
& $\|\boldsymbol{\Psi}\|$ & $N_{\mathrm{it}}$
& $\rho_{\mathrm{max}}$ [km]
& $\Delta r_{\mathrm{tot}}$ [km]
& $\Delta v_{\mathrm{tot}}$ [m/s]\\

\midrule

\multirow{2}{*}{SMi}
& NL1 & 0 & \multirow{2}{*}{20}
& $2.577\cdot10^{-8}$ & 11 & \multirow{2}{*}{40}
& $7.308\cdot10^{-8}$ & $1.319\cdot10^{-8}$ \\

& NL2 & 180 &
& $6.931\cdot10^{-7}$ & 6 &
& $9.974\cdot10^{-8}$ & $1.761\cdot10^{-8}$ \\

\addlinespace[4pt]

\multirow{2}{*}{SEn}
& NL1 & 0 & \multirow{2}{*}{20}
& $3.497\cdot10^{-7}$ & 6 & \multirow{2}{*}{50}
& $1.803\cdot10^{-7}$ & $2.218\cdot10^{-7}$ \\

& NL2 & 180 &
& $6.936\cdot10^{-7}$ & 7 &
& $1.587\cdot10^{-7}$ & $1.131\cdot10^{-7}$ \\

\addlinespace[4pt]

\multirow{2}{*}{STe}
& NL1 & 0 & \multirow{2}{*}{20}
& $2.878\cdot10^{-7}$ & 2 & \multirow{2}{*}{60}
& $8.577\cdot10^{-8}$ & $8.543\cdot10^{-9}$ \\

& NL2 & 180 &
& $8.011\cdot10^{-8}$ & 2 &
& $7.070\cdot10^{-8}$ & $5.792\cdot10^{-9}$ \\

\addlinespace[4pt]

\multirow{2}{*}{SDi}
& NL1 & 0 & \multirow{2}{*}{20}
& $1.302\cdot10^{-7}$ & 6 & \multirow{2}{*}{75}
& $2.378\cdot10^{-7}$ & $1.145\cdot10^{-8}$ \\

& NL2 & 180 &
& $1.323\cdot10^{-7}$ & 5 &
& $2.524\cdot10^{-7}$ & $1.343\cdot10^{-8}$ \\

\addlinespace[4pt]

\multirow{2}{*}{SRh}
& NL1 & 0 & \multirow{2}{*}{20}
& $9.975\cdot10^{-9}$ & 6 & \multirow{2}{*}{100}
& $6.030\cdot10^{-8}$ & $2.447\cdot10^{-9}$ \\

& NL2 & 180 &
& $1.290\cdot10^{-7}$ & 2 &
& $3.288\cdot10^{-7}$ & $7.253\cdot10^{-9}$ \\

\bottomrule

\end{tabular}

\label{tab:bounded_orbit_results}

\end{table*}
\subsection{Heteroclinic connections}
\label{subsec:connection_results}
The MS formulation is used to transition selected reference heteroclinic connection candidates to the refined dynamical model. Each corrected trajectory comprises an initial Region~B segment spanning two revolutions about the departure halo, a Region~A connection initialized from the unstable- and stable-manifold arcs, and a final Region~B segment spanning two revolutions about the arrival halo-like orbit. Each branch is discretized using four nodes along the Region~A segment and three nodes for each of the two halo revolutions contained in Region~B.

\begin{figure*}[htpb]
    \centering
    \begin{subfigure}{0.85\textwidth}
        \centering
        \includegraphics[width=\linewidth]{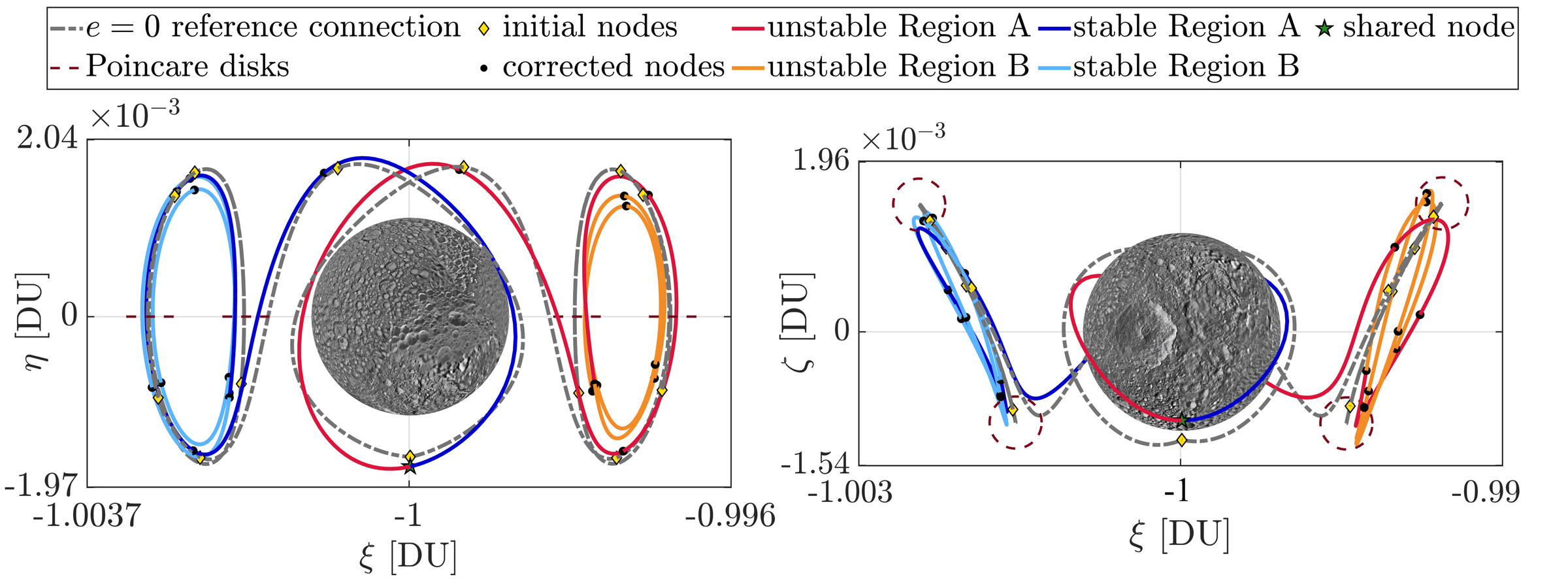}
        \caption{Type A - Saturn-Mimas system.}
    \end{subfigure}
    
    
    \begin{subfigure}{0.87\textwidth}
        \centering
        \includegraphics[width=\linewidth]{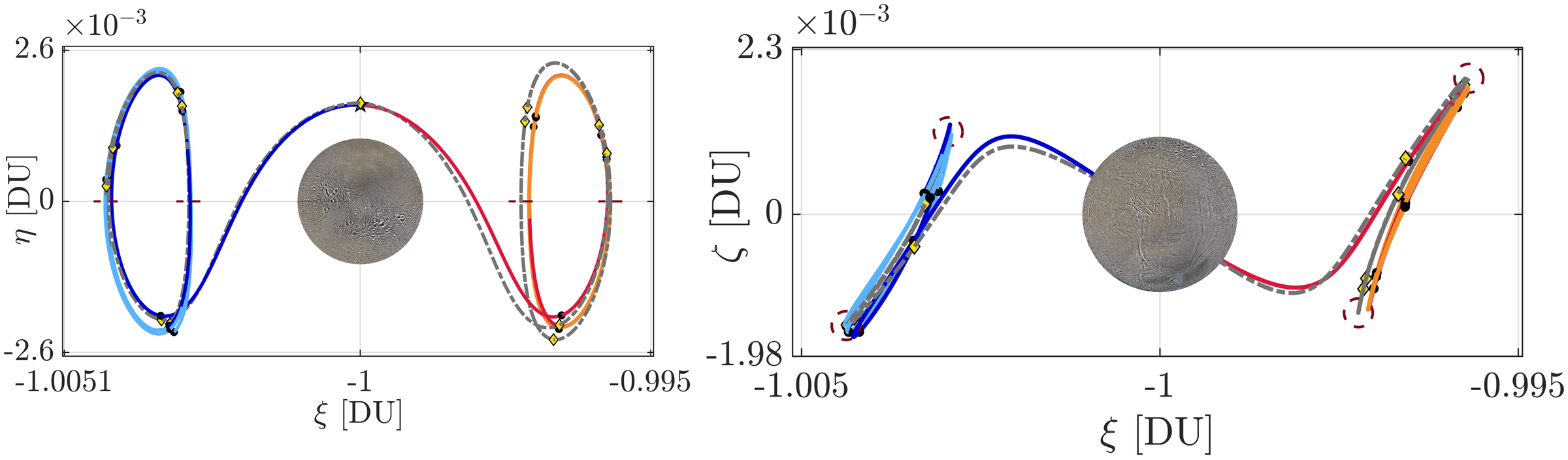}
                   \caption{Type B - Saturn-Enceladus system.}
    \end{subfigure}
    
    
    \begin{subfigure}{0.75\textwidth}
        \centering
        \includegraphics[width=\linewidth]{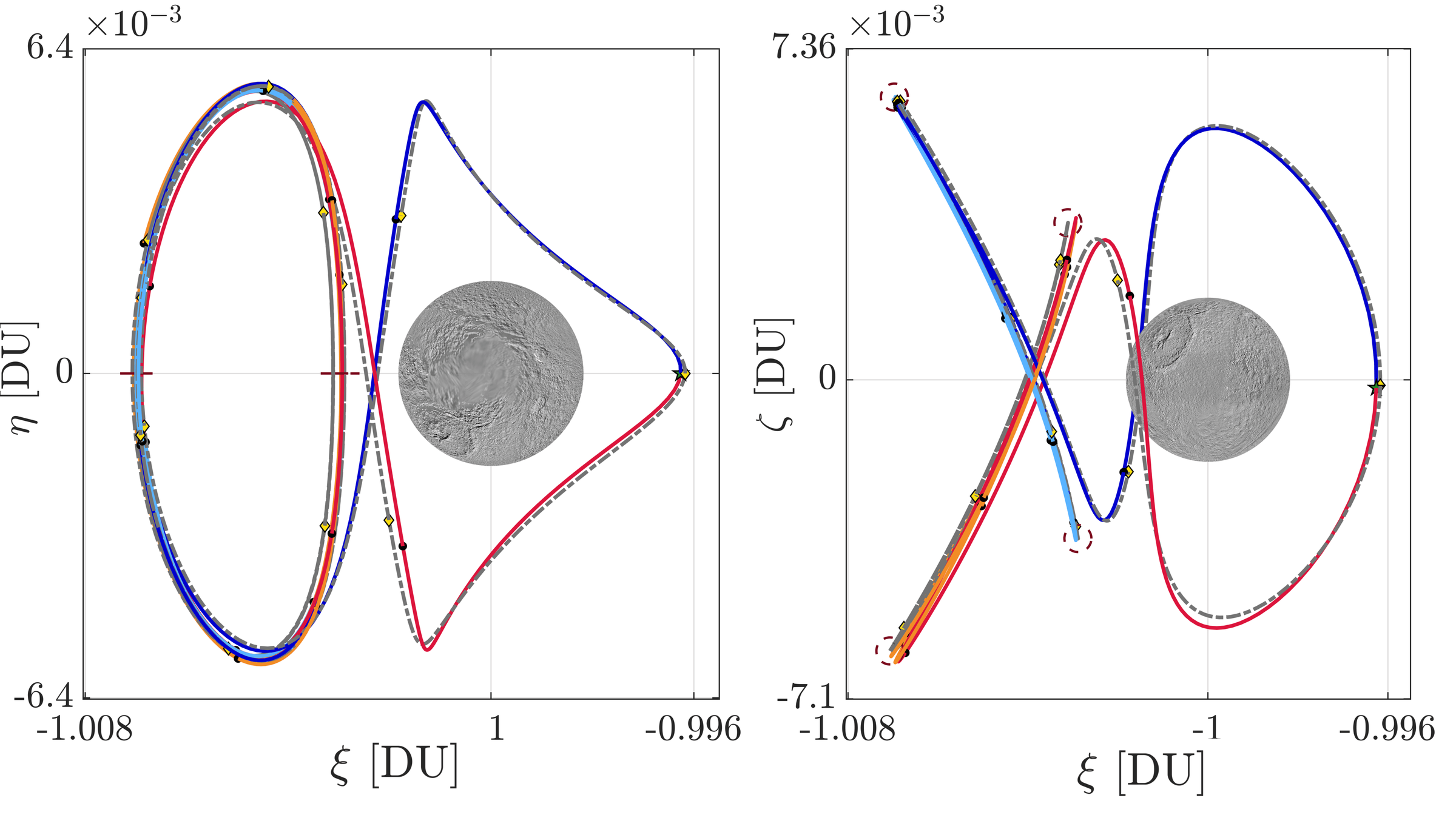}
                \caption{Type C - Saturn-Tethys system.}
    \end{subfigure}
    
        \vspace{-0.2cm}
        
    \caption{Planar projections of representative heteroclinic connections (Types A to C) in barycentric synodic pulsating reference frame.}
    \label{fig:corrected_connections1}
\end{figure*}

\begin{figure*}[!t]
    \centering
    
    \vspace{0.4cm}

    \begin{subfigure}{0.72\textwidth}
        \centering
        \includegraphics[width=\linewidth]{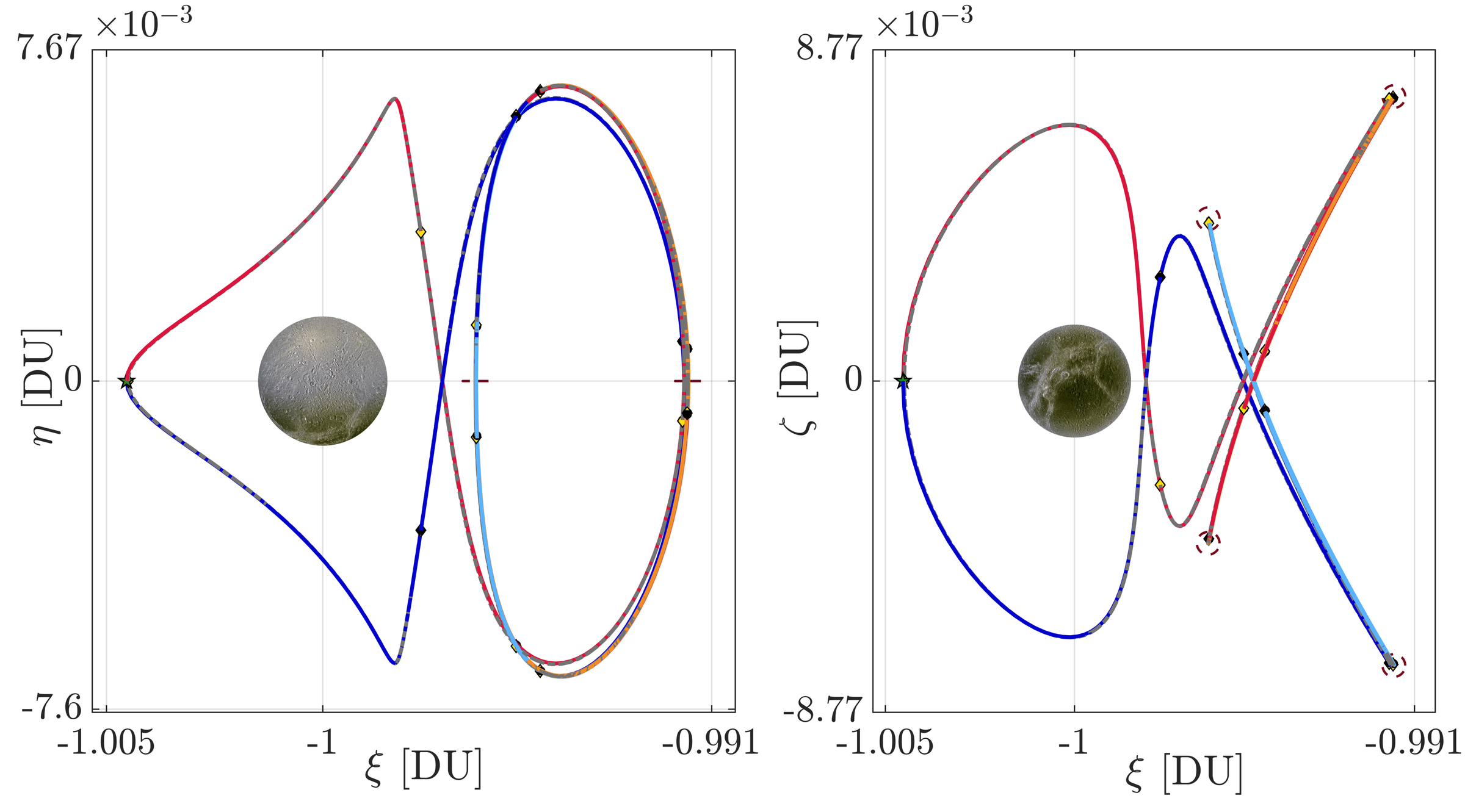}
                \caption{Type D - Saturn-Dione system.}
    \end{subfigure}

    \vspace{0.4cm}

    \begin{subfigure}{1\textwidth}
        \centering
        \includegraphics[width=\linewidth]{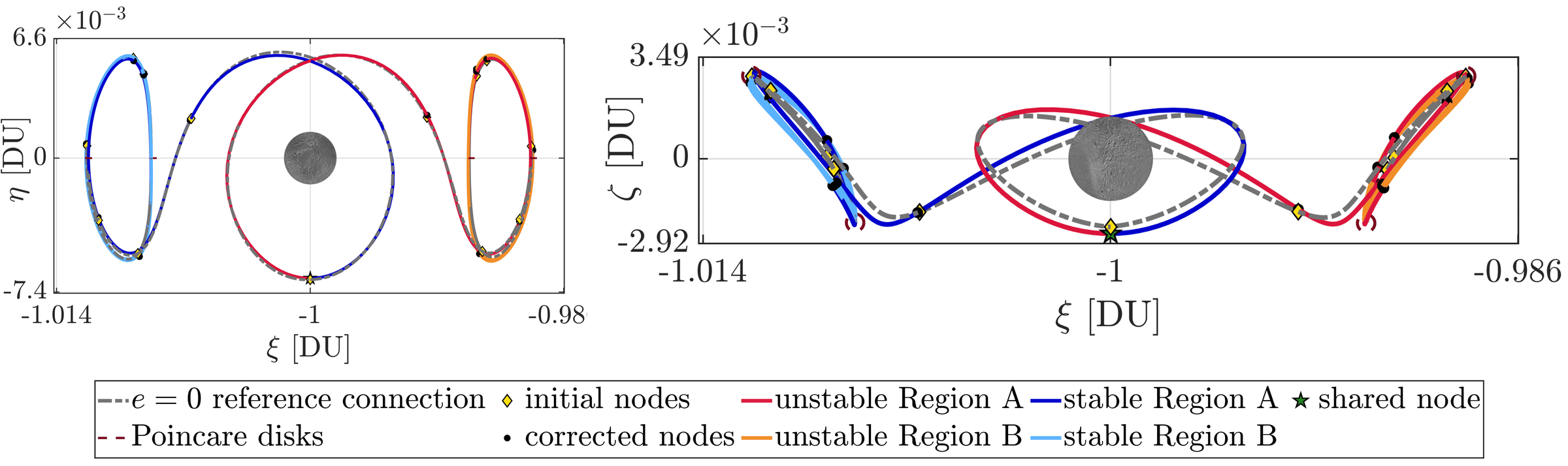}
                \caption{Type A - Saturn-Rhea system.}
    \end{subfigure}
    
        
    \caption{Planar projections of representative heteroclinic connections (Types D and A) in barycentric synodic pulsating reference frame.}
    \label{fig:corrected_connections2}
\end{figure*}

The correction is performed for initial phase values of $\theta_0\in\{0^\circ,90^\circ,180^\circ,270^\circ\}$. The reference search in $M_c$ identified all connection types in both transfer directions for each ILM, except for Type~B in the Saturn--Mimas system, for which no pair of stable- and unstable-manifold intersections satisfied the prescribed matching tolerances. For all available reference connections, the MS correction converges at each tested value of $\theta_0$. For brevity, Figs.~\ref{fig:corrected_connections1} and \ref{fig:corrected_connections2} show one representative corrected trajectory for each Saturn--moon system: Type~A for Mimas, Type~B for Enceladus, Type~C for Tethys, Type~D for Dione, and Type~A for Rhea. Each trajectory is depicted in the corresponding barycentric synodic pulsating frame. The numerical diagnostics for these examples are reported in Table~\ref{tab:con_results}.
The representative connections in Table~\ref{tab:con_results} span total durations $\Delta T_{\mathrm{tot}}$ from $79.49$~hours for Mimas to $379.3$~hours for Rhea, including both Region~A and the two Region~B segments. 
As reported in ~\cite{pozzi2026low}, in the $J_2$-CR3BP reference trajectories, the independently computed stable- and unstable-manifold branches do not coincide exactly on the matching section $\Sigma$. For the selected examples, the original position and velocity mismatches, denoted by $e_{r,\mathrm{CR3BP}}$ and $e_{v,\mathrm{CR3BP}}$, respectively, range from $0.18$ to $8.70$~km and from $0.12$ to $6.40$~m/s. In the present formulation, the single shared state eliminates this mismatch at $\Sigma$ by construction. Continuity along the shooting mesh is achieved with cumulative position and velocity defects no greater than $1$~mm and $1$~mm/s, respectively. These diagnostics show that the correction builds a numerically continuous trajectory across the complete mesh.
The corrected Region B segments also satisfy the prescribed Poincar\'e boundedness constraints throughout the two revolutions included at each end of the connection. Consequently, the transition to $M_f$ preserves the bounded phases adjoining the low-energy passage.


\begin{table*}[t]

\caption{Multiple-shooting results for representative corrected heteroclinic connections.}

\centering
\small

\begin{tabular}{@{}lccccccccc@{}}

\toprule

Connection
& $\rho_{\max}$
& $\theta_0$
& $\Delta T_{\mathrm{tot}}$
& $\|\boldsymbol{\Psi}\|$
& $N_{\mathrm{it}}$
& $\Delta r_{\mathrm{tot}}$
& $\Delta v_{\mathrm{tot}}$
& $e_{r,\mathrm{CR3BP}}$
& $e_{v,\mathrm{CR3BP}}$ \\

& [km]
& [degree]
& [hour]
& [-]
& [-]
& [km]
& [m/s]
& [km]
& [m/s] \\

\midrule

Type A (SMi)
& 40
& 180
& 79.49
& $3.8 \cdot 10^{-7}$
& 11
& $9.3 \cdot 10^{-7}$
& $3.1 \cdot 10^{-7}$
& 8.70
& 6.40 \\

Type B (SEn)
& 50
& 0
& 103.7
& $1.2 \cdot 10^{-8}$
& 10
& $3.1 \cdot 10^{-8}$
& $4.3 \cdot 10^{-7}$
& 3.25
& 2.10 \\

Type C (STe)
& 60
& 180
& 170.1
& $1.2 \cdot 10^{-7}$
& 4
& $2.9 \cdot 10^{-7}$
& $3.4 \cdot 10^{-8}$
& 0.18
& 0.12 \\

Type D (SDi)
& 75
& 0
& 247.1
& $1.6 \cdot 10^{-8}$
& 8
& $5.2 \cdot 10^{-8}$
& $2.3 \cdot 10^{-7}$
& 1.42
& 0.86 \\

Type A (SRh)
& 100
& 180
& 379.3
& $2.1 \cdot 10^{-7}$
& 10
& $4.6 \cdot 10^{-7}$
& $1.8 \cdot 10^{-7}$
& 0.64
& 0.37 \\

\bottomrule

\end{tabular}

\label{tab:con_results}

\end{table*}

\subsection{Observational performance}
\label{subsec:mission_relevant_assessment}

The corrected trajectories are assessed in terms of quantities relevant to science-orbit design, namely altitude, moon-relative inertial speed, flight time, surface coverage, polar visibility, and revisit intervals. The purpose is to determine whether the transition from the $M_c$ reference solutions preserves the favorable observational properties of the selected low-energy connections identified in the previous study~\cite{pozzi2026low}. Under the adopted tidal-locking assumption, the barycentric synodic pulsating frame is treated as surface-fixed for the computation of surface visibility.

\begin{figure}[H]
    \centering
    \begin{subfigure}{\linewidth}
        \centering
        \includegraphics[width=0.8\linewidth]{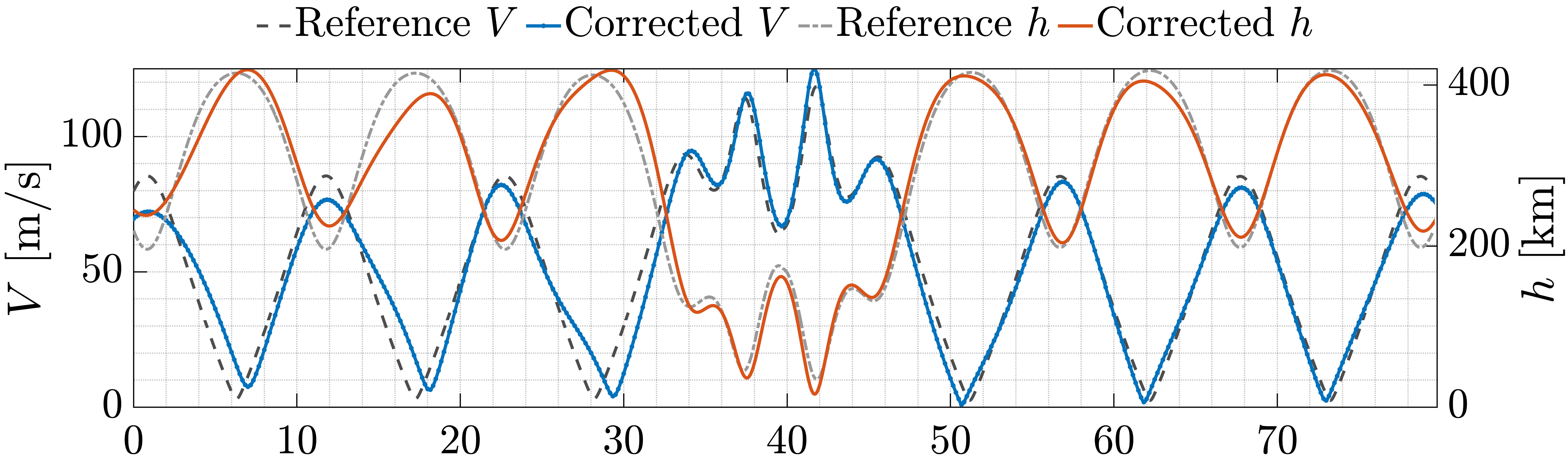}
    \end{subfigure}

    \begin{subfigure}{\linewidth}
        \centering
        \includegraphics[width=0.8\linewidth]{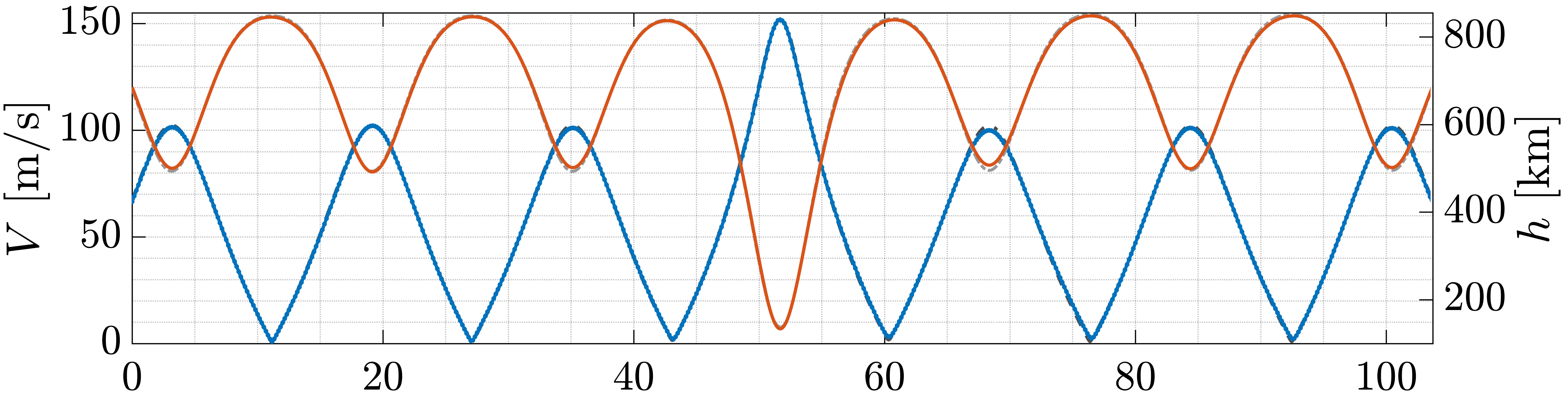}
    \end{subfigure}

    \begin{subfigure}{\linewidth}
        \centering
        \includegraphics[width=0.8\linewidth]{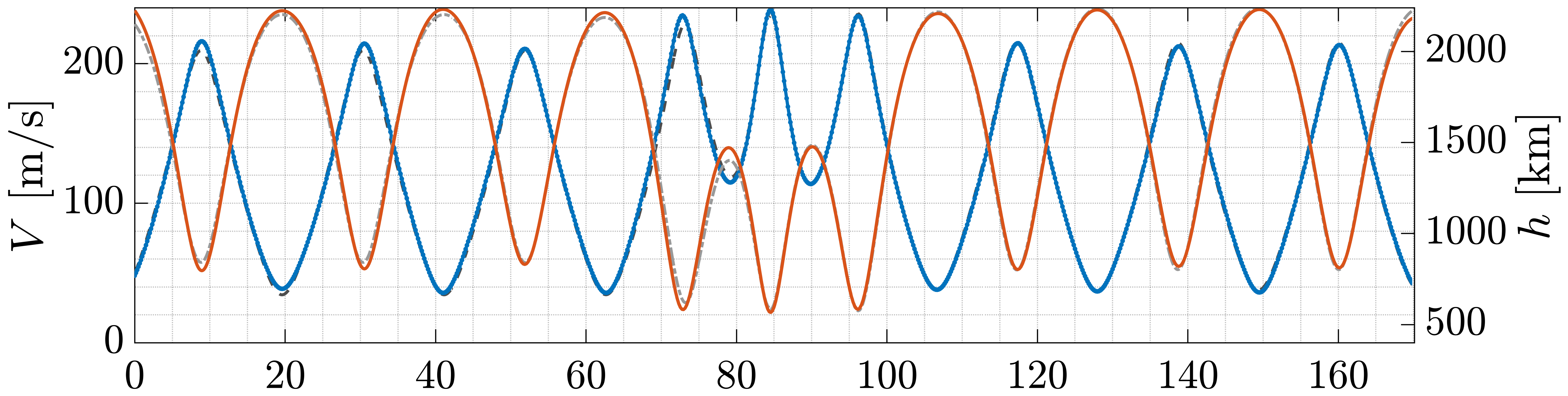}
    \end{subfigure}

    \begin{subfigure}{\linewidth}
        \centering
        \includegraphics[width=0.8\linewidth]{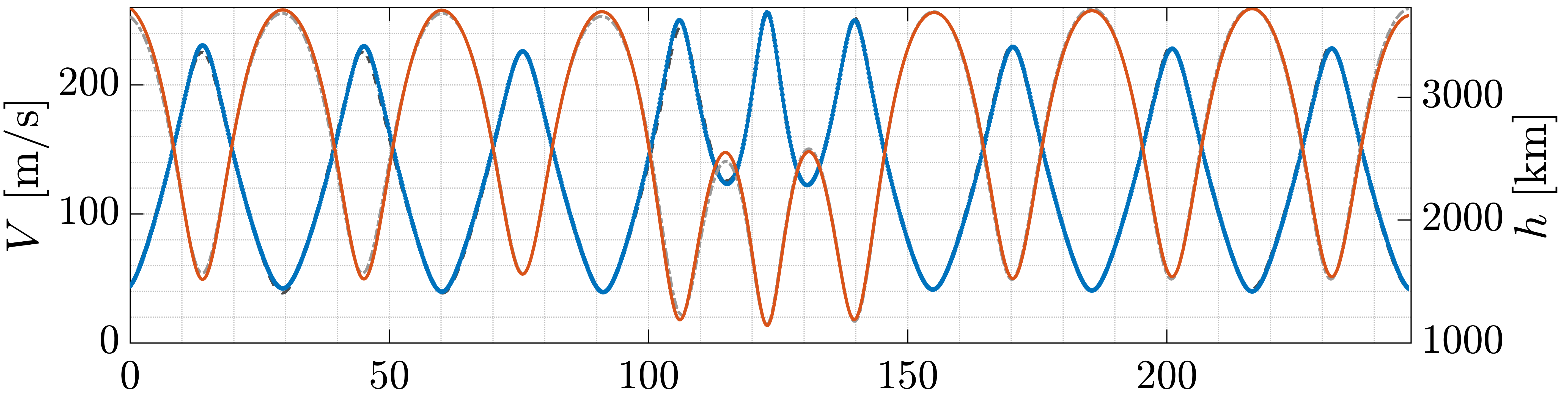}
    \end{subfigure}

    \begin{subfigure}{\linewidth}
        \centering
        \includegraphics[width=0.8\linewidth]{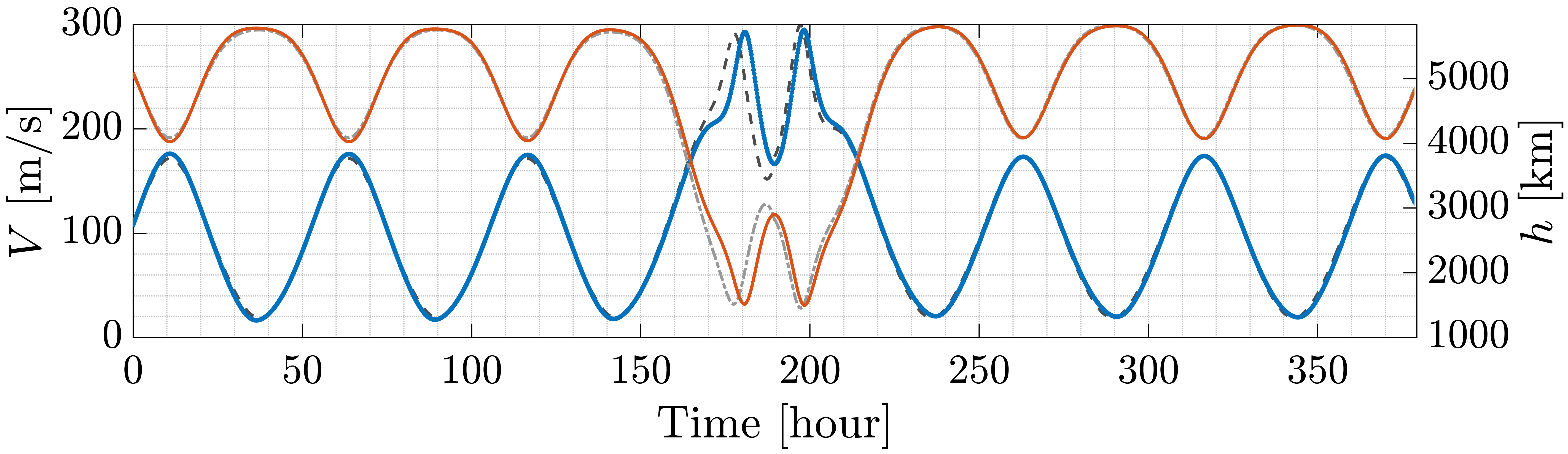}
    \end{subfigure}
    \caption{Time history of altitude $h$ and velocity $V$ relative to the moon for the selected connections. From top to bottom: SMi (Type A), SEn (Type B), STe (Type C), SDi (Type D), and SRh (Type A) systems.}
    \label{fig:hv}
\end{figure}

Figure~\ref{fig:hv} compares the altitude $h$ time history and the magnitude of the moon-relative inertial velocity $V$ of the reference and corrected trajectories. The features are retained in all five systems: repeated altitude and speed excursions characterize the two Region B segments, while the connecting segment introduces a sequence of closer approaches. 

\begin{figure}[H]
    \centering
    \includegraphics[width=0.45\linewidth]{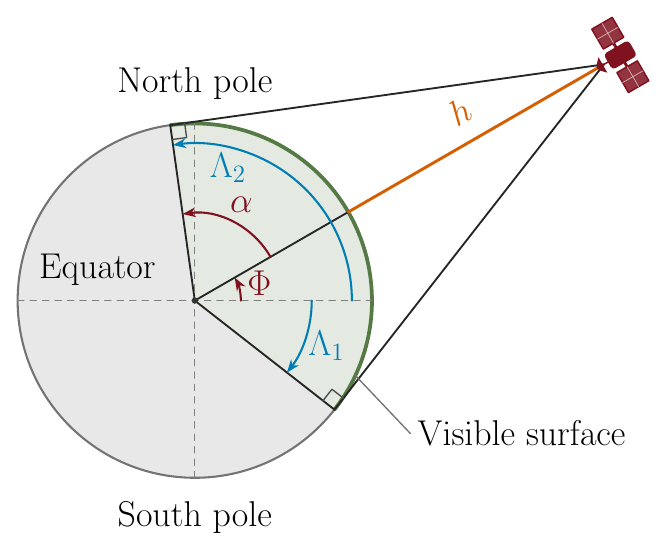}
    \caption{Instantaneous coverage parameters, $\Lambda_1$ and $\Lambda_2$. The shaded region (in green) indicates the portion of the surface instantaneously visible from the spacecraft.}
    \label{LambdaScheme}
\end{figure}

The visibility geometry is illustrated in Fig.~\ref{LambdaScheme}. The instantaneous latitudinal extent of the visible surface is described by the parameters \(\Lambda_1\) and \(\Lambda_2\), which define the limits of the central angle of coverage (\(2\alpha\)), measured positively northward from the equator. These parameters are defined by
\begin{equation}
\begin{aligned}
\Lambda_1 &= \phi - \alpha,\\
\Lambda_2 &= \phi + \alpha,
\end{aligned}
\qquad
\text{with}
\qquad
\alpha = \cos^{-1}\left(\frac{R}{R+h}\right).
\end{equation}
where \(\phi\) is the latitude of the spacecraft, measured from the equatorial plane of the moon and positive northward. 
Values of $\Lambda_1<-90^\circ$ or $\Lambda_2>90^\circ$ indicate that the South (SP) or North pole (NP), respectively, lies within the visible spherical cap.

\begin{figure}
    \centering
    \begin{subfigure}{\linewidth}
        \centering
        \includegraphics[width=0.8\linewidth]{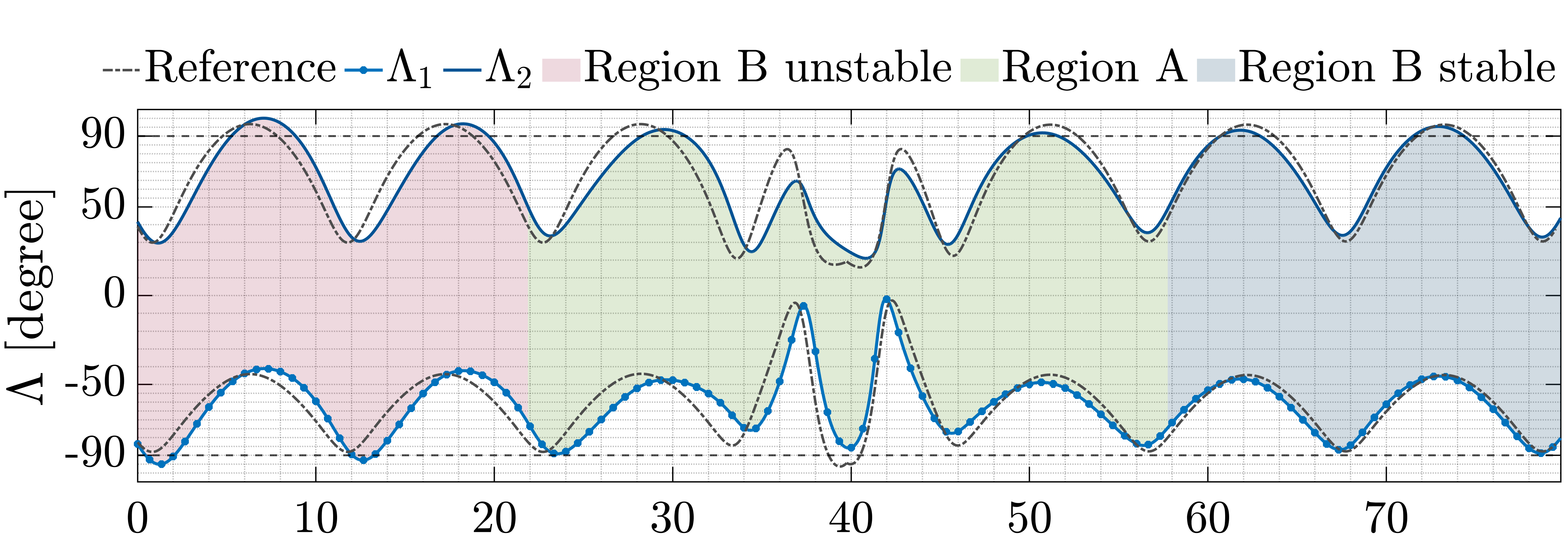}
    \end{subfigure}

    \begin{subfigure}{\linewidth}
        \centering
        \includegraphics[width=0.8\linewidth]{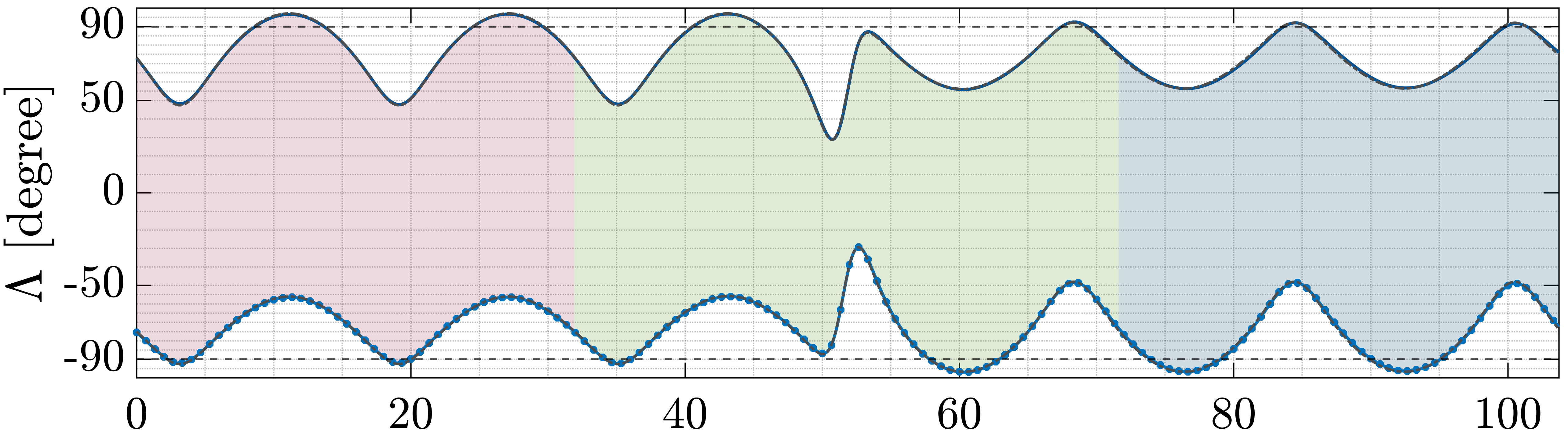}
    \end{subfigure}

    \begin{subfigure}{\linewidth}
        \centering
        \includegraphics[width=0.8\linewidth]{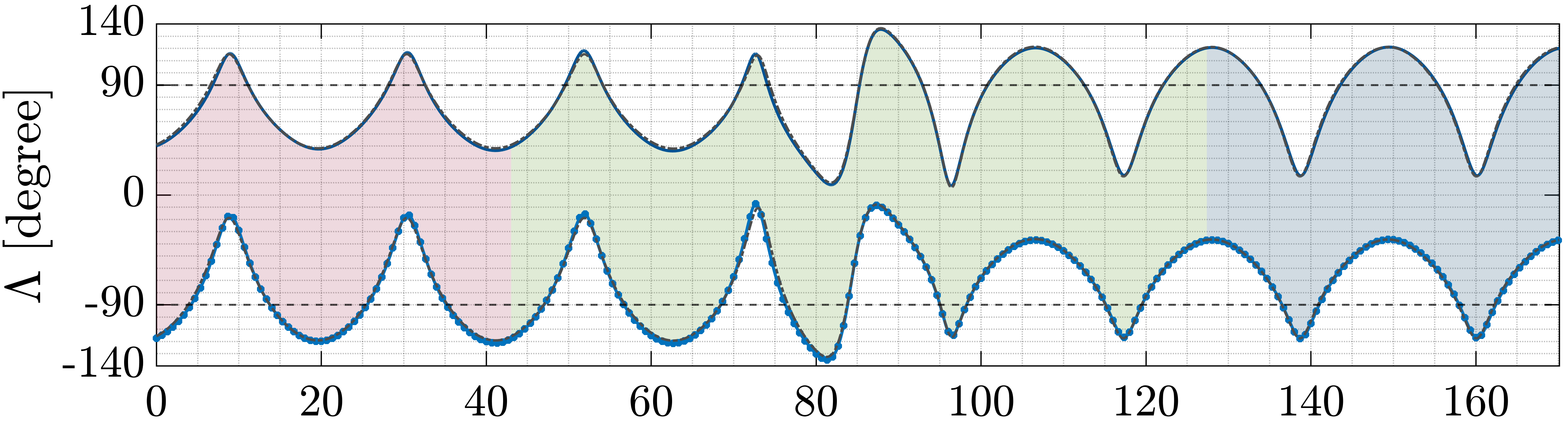}
    \end{subfigure}

    \begin{subfigure}{\linewidth}
        \centering
        \includegraphics[width=0.8\linewidth]{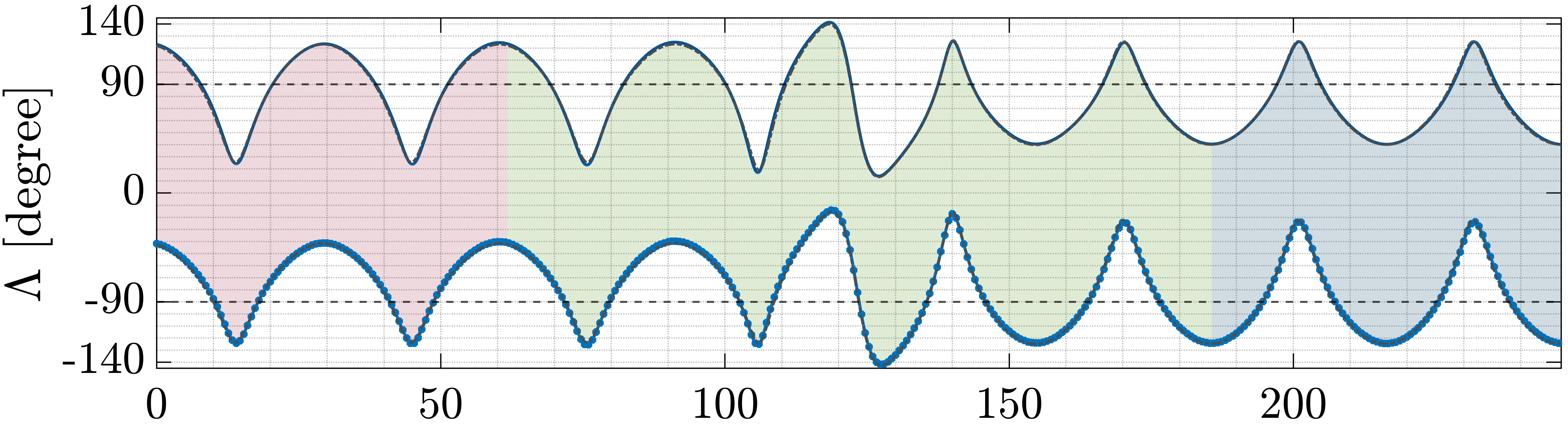}
    \end{subfigure}

    \begin{subfigure}{\linewidth}
        \centering
        \includegraphics[width=0.8\linewidth]{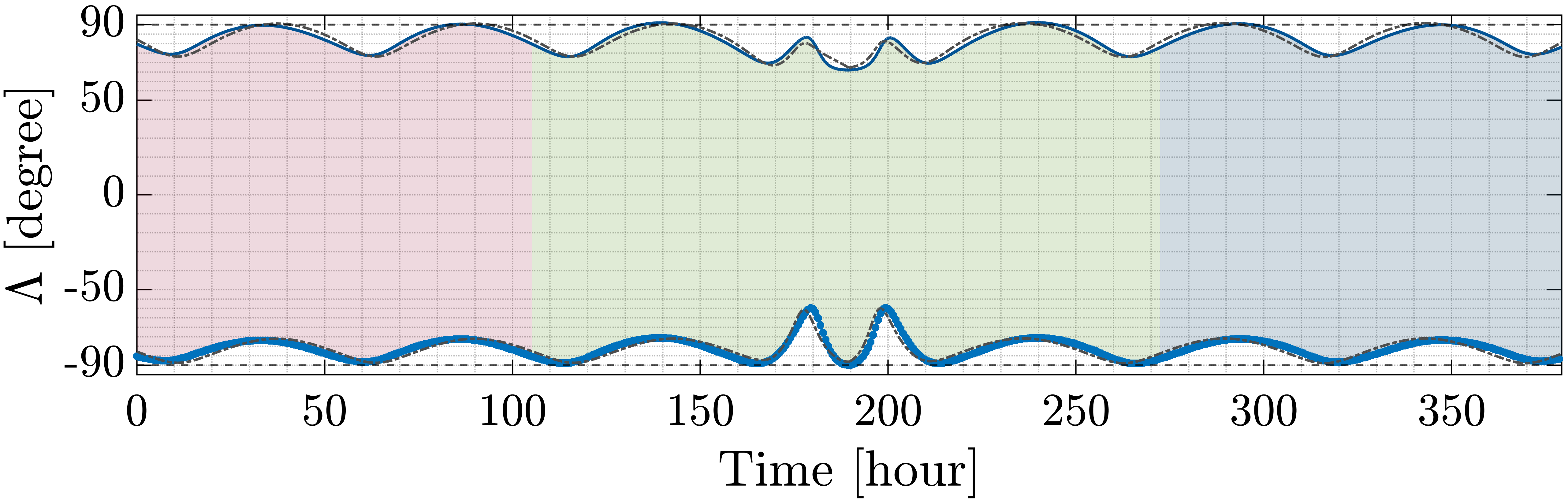}
    \end{subfigure}
    \caption{Time histories of $\Lambda_1$ and $\Lambda_2$ for the five selected connections. From top to bottom: SMi (Type A), SEn (Type B), STe (Type C), SDi (Type D), and SRh (Type A) systems.}
    \label{fig:lambdapics}
\end{figure}

Figure~\ref{fig:lambdapics} compares the evolution of the two angles of the reference orbits with those of the corrected trajectories. The green shading identifies Region~A, while the red and blue shading distinguish the departure- and arrival-side Region~B portions. The curves show that the MS correction largely preserves the pattern of latitudinal access. In particular, the Enceladus, Tethys, and Dione examples retain repeated access to both polar regions. For Tethys and Dione, $\Lambda_1$ repeatedly falls below $-90^\circ$ and $\Lambda_2$ exceeds $90^\circ$, confirming multiple access to the southern and northern poles, respectively.


{The total overflight time \(\tau\) is defined as the cumulative visibility of a specific surface point with longitude $\lambda_j$ and latitude $\beta_j$, and is evaluated as}
\begingroup
\small
\begin{equation}
    \tau(\lambda_j,\beta_j)
    =
    \sum_{i=1}^{K}
    \begin{cases}
        \delta t,
        & \theta_e(\lambda_j,\beta_j,t_i)\geq0,\\
        0,
        & \theta_e(\lambda_j,\beta_j,t_i)<0.
    \end{cases}
    \label{eq:overflight_time}
\end{equation}
\endgroup
where $\theta_e$ is the spacecraft elevation angle above the local horizon. Thus, the time step $\delta t$ contributes to $\tau$ only when $\theta_e$ is non-negative. The computation of $\tau$ is performed in the moon-centered synodic pulsating reference frame, which rotates at the same rate as the moon about its spin axis, due to tidal locking with Saturn. Moreover, the moon surface is discretized using a cell-centered longitude-latitude grid with angular step $0.02~\mathrm{rad}$ ($\approx$ 1.15 degree). A surface location is considered covered when $\tau(\lambda,\beta)>0$. To account for the unequal cell areas of the uniform longitude-latitude grid, the coverage $\mathcal{C}$ is computed as the ratio of the total area of the covered cells to the total surface area

\begin{figure}
    \centering
    \begin{subfigure}{\linewidth}
        \centering
        \includegraphics[width=0.8\linewidth]{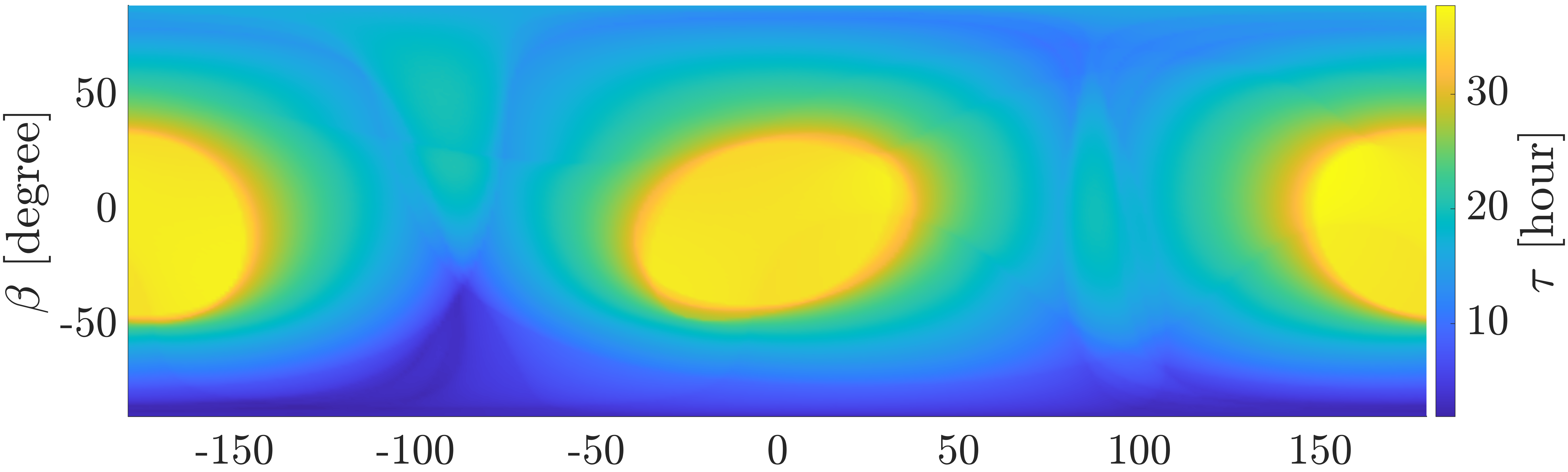}
    \end{subfigure}

    \begin{subfigure}{\linewidth}
        \centering
        \includegraphics[width=0.8\linewidth]{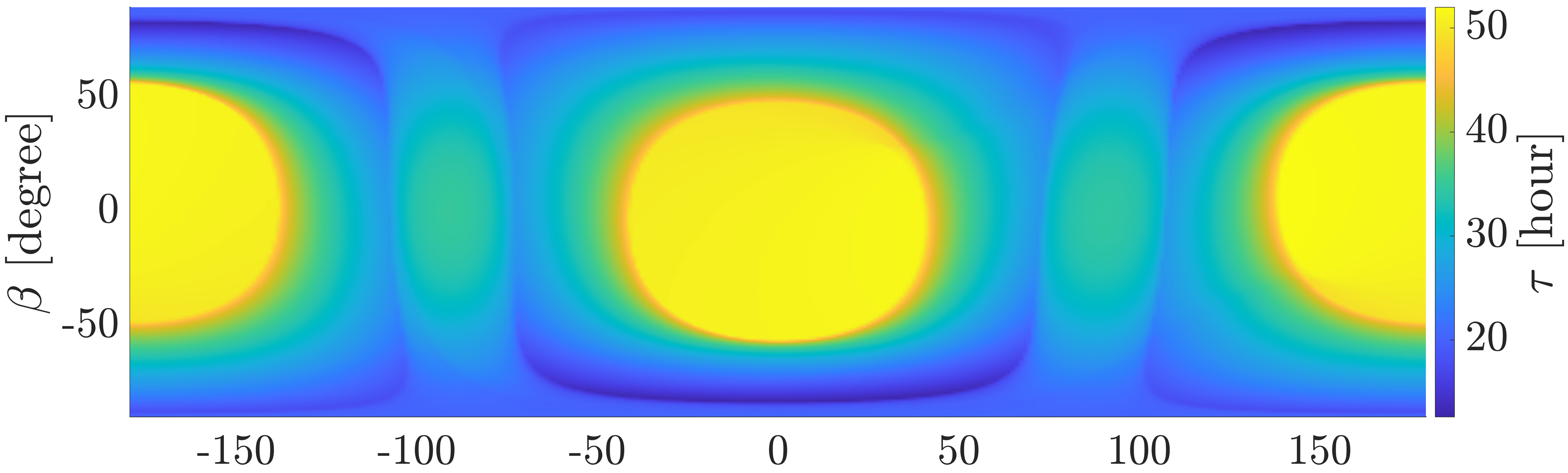}
    \end{subfigure}

    \begin{subfigure}{\linewidth}
        \centering
        \includegraphics[width=0.8\linewidth]{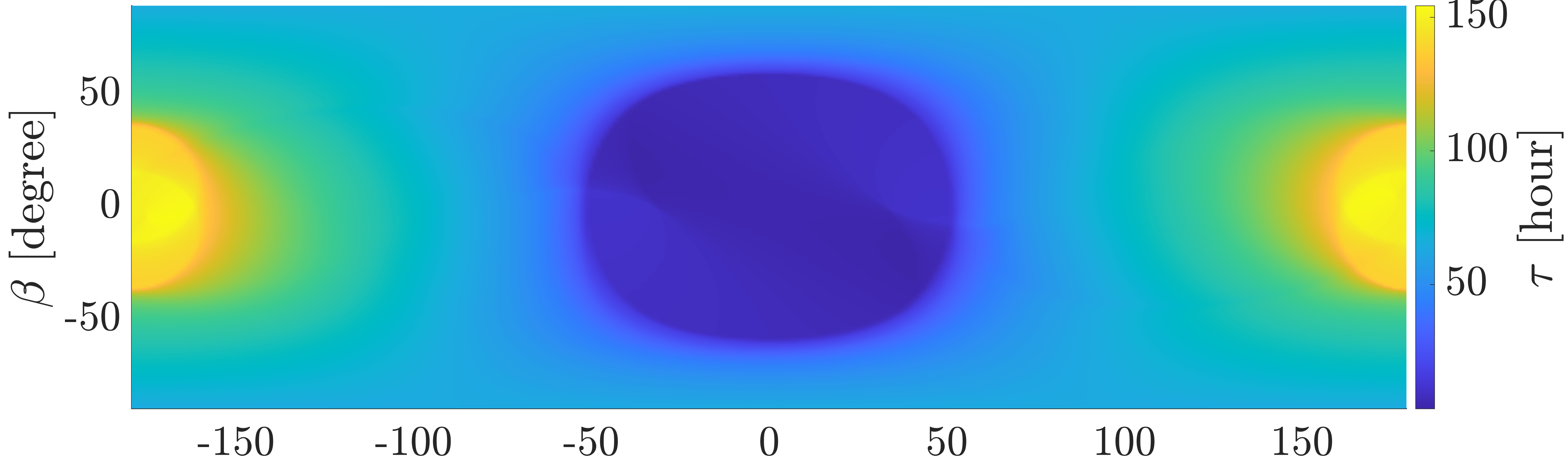}
    \end{subfigure}

    \begin{subfigure}{\linewidth}
        \centering
        \includegraphics[width=0.8\linewidth]{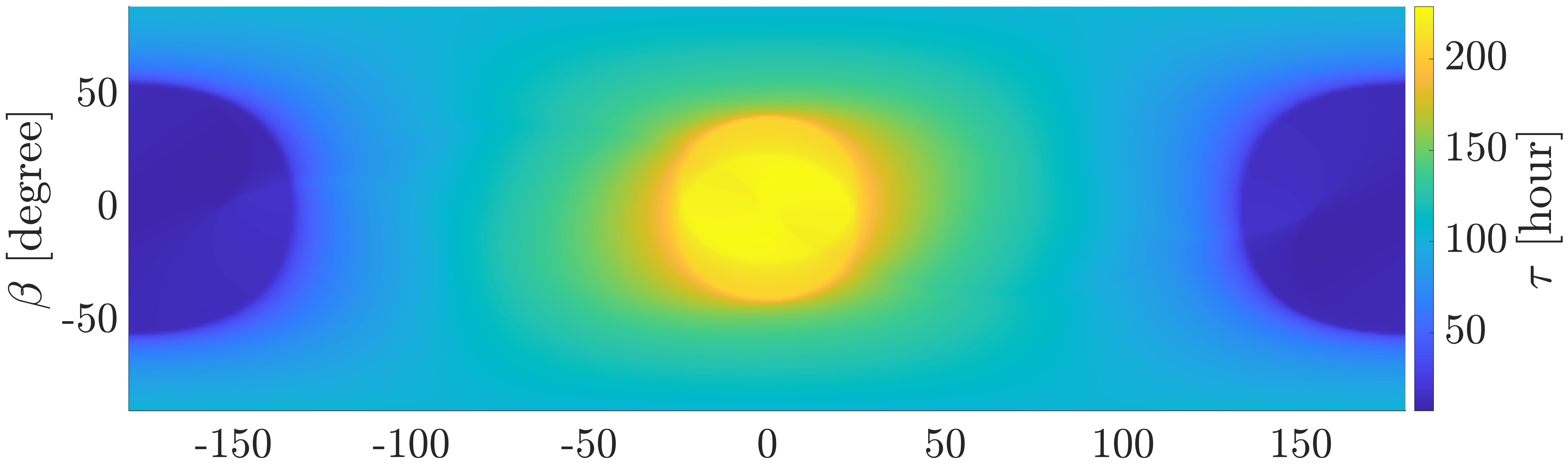}
    \end{subfigure}

    \begin{subfigure}{\linewidth}
        \centering
        \includegraphics[width=0.8\linewidth]{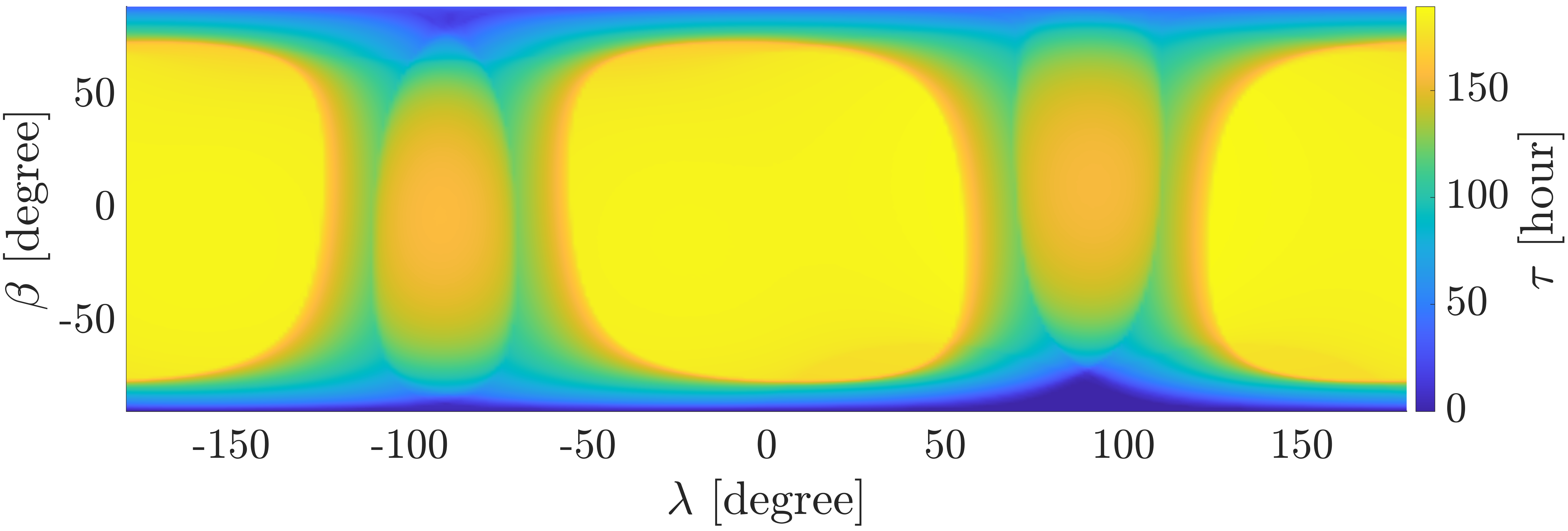}
    \end{subfigure}
    \caption{Geographical maps of $\tau$ for the five selected connections. From top to bottom: SMi (Type A), SEn (Type B), STe (Type C), SDi (Type D), and SRh (Type A) systems.}
    \label{fig:tau}
\end{figure}

\begingroup
\small
\begin{equation}
    \mathcal{C}
    =
    \frac{
        \sum_{j} A_j
    }{
        A_{\mathrm{tot}}
    }, \quad \text{with} \quad
A_j = 0 \quad \text{if} \quad \tau(\lambda_j,\beta_j)=0.
    \label{eq:area_weighted_coverage}
\end{equation}
\endgroup
Here, $A_j$ is the spherical area of cell $j$, and
$A_{\mathrm{tot}}$ is the total surface area of the moon. The numerator includes only grid cells with nonzero accumulated visibility. The geographical maps are reported in Fig.~\ref{fig:tau}.

The polar-cap metrics in Table~\ref{tab:polar_coverage_metrics} complement the angular and geographical descriptions. A cap is counted as visible whenever at least one sampled surface cell at $\beta\geq85^\circ$ or $\beta\leq-85^\circ$ is in view. The Enceladus trajectory provides nearly balanced polar access, with approximately $29.4$ and $29.3$~hours of North- and South-cap visibility over $103.7$~hours. The corresponding values for Tethys are $69.6$ and $68.7$~hours over $170.1$~hours, approximately $41\%$ of the duration for each cap. Dione provides $110.1$ and $111.2$~hours over $247.1$~hours, approximately $45\%$ for each cap. The selected Mimas and Rhea trajectories instead favor the northern cap: the respective North/South durations are $23.3/7.81$~hours and $133.0/103.7$~hours. These asymmetries pertain to the selected connection geometries and should not be interpreted as intrinsic limitations of the moon systems. Alternative connection types and their inverse transfers are available for each ILM, enabling trajectories to be selected according to specific polar-observation requirements.

Revisit intervals are defined as the gaps between consecutive visibility windows. Hence, the maximum revisit time represents the longest continuous interval without access to the corresponding cap. 
The surface-coverage and polar-access results of the selected science orbits are collected in Table~\ref{tab:polar_coverage_metrics}. 
For the Rhea case, the NP visibility decreases from $135.5$ to $133.0$~hours, while SP visibility increases from $98.0$ to $103.7$~hours with the transition to $M_f$. Overall, the corrected trajectories retain the principal observational features of their circular references, including complete surface coverage and repeated opportunities to observe the polar regions. The ability to obtain dynamically continuous connections while retaining these observation opportunities supports the proposed model-transition strategy.

\begin{table*}[t]
    \centering
    \small
    \caption{{Coverage metrics for science orbits in the complete model $M_f$.}}
    \label{tab:polar_coverage_metrics}
    {\renewcommand{\arraystretch}{1}

\begin{tabular}{lrrrrrr}
        \hline
        Connection &
        Surface &
        Time of &
        NP  &
        SP  &
        Max NP  &
        Max SP  \\
         &
        coverage &
        flight&
        visibility &
        visibility &
        revisit time&
        revisit time\\
         &
        [\%] &
        [hour] &
        [hour] &
        [hour] &
        [hour] &
        [hour] \\
        \hline
        Type A (SMi) &
        100.0 &
        79.5 &
        23.3 &
        7.81 &
        17.2 &
        27.6 \\
        Type B (SEn) &
        100.0 &
        103.7 &
        29.4 &
        29.3 &
        13.1 &
        13.0 \\
        Type C (STe) &
        100.0 &
        170.1 &
        69.6 &
        68.7 &
        16.5 &
        16.4 \\
        Type D (SDi) &
        100.0 &
        247.1 &
        110.1 &
        111.2 &
        22.3 &
        22.4 \\
        Type A (SRh) &
        100.0 &
        379.3 &
        133.0 &
        103.7 &
        76.9 &
        41.5 \\
        \hline
    \end{tabular}}
\end{table*}

\section{Conclusions}
\label{conclusions}

This work advances the transition of low-energy science trajectories from the $J_2$-CR3BP toward high-fidelity trajectory design for the exploration of multi-moon systems. The objective is to reconstruct halo orbits and manifold-based connections obtained in the circular framework while preserving their favorable geometrical and observational properties under enhanced dynamics. The methodology is applied to the five Saturnian Inner Large Moons: Mimas, Enceladus, Tethys, Dione, and Rhea. To identify the dynamical effects needed for this transition, a hierarchy of models is formulated by introducing, separately and jointly, the elliptic relative motion of the primaries and the gravitational action of additional bodies, while retaining the $J_2$ contributions of both primaries in all models.

The perturbation analysis highlights the need to refine the reference trajectories to account for the non-circular motion of the primaries and external-body gravity. In the reported one-system-period comparisons, eccentricity produces larger position and velocity deviations than any individual external perturber for both Mimas references and Enceladus NL1. For Mimas, the eccentricity-induced position deviation reaches the order of $10^4$~km. For Tethys and Rhea, the largest individual external-body responses exceed the eccentricity-induced deviations in both metrics. These findings support retaining both perturbation classes in the target model $M_f$, namely the $J_2$-ER3BP augmented with ephemeris-based point-mass perturbations from the other selected moons and the Sun.

A fixed-arc multiple-shooting formulation is developed to transition the reference trajectories to $M_f$. The method enforces state continuity between propagated arcs and uses Poincar\'e-section constraints to maintain bounded motion near the reference halos. This allows the corrected trajectories to retain a halo-like geometry while adjusting to the perturbed dynamics. For heteroclinic connections, these boundedness constraints are imposed only on the departure- and arrival-side halo segments, while a single shared state on the matching section eliminates the original mismatch between the independently computed stable- and unstable-manifold branches. The same formulation therefore treats both halo-like bounded orbits and the low-energy passages connecting them.

The correction converges for all tested Saturn--moon systems and halo families. The halo-like examples reported in this work span $20$ reference-halo periods; this duration is a selectable parameter and can be varied or extended by adapting the shooting mesh and repeating the correction over the required interval. All available reference connection candidates are also transitioned successfully at all tested initial phases. The representative corrected connections span approximately $79.5$--$379.3$~hours, with cumulative position and velocity continuity defects below $1$~mm and $1$~mm/s, respectively, as required for operations. These results demonstrate that the reference pathways can be reconstructed as ballistic trajectories in the perturbed model, with no station-keeping maneuvers introduced over the corrected intervals. The finite-duration formulation provides a framework for pursuing longer science phases by extending the shooting mesh and repeating the correction for the required observation horizon.

The observational assessment shows that this dynamical refinement preserves the scientific potential of the selected trajectories. Under the adopted visibility criterion and surface discretization, each representative corrected connection achieves $100\%$ surface coverage of its target moon, while retaining repeated access to the polar regions. For Enceladus, cumulative visibility of the northern and southern polar caps reaches approximately $29.4$ and $29.3$~hours, respectively, over a $103.7$~hours trajectory. For Tethys and Dione, the corresponding visibility of each cap amounts to approximately $41\%$ and $45\%$ of the trajectory duration. These three-dimensional trajectories consequently remain suitable candidates for science phases combining global surface coverage with repeated polar observations.
The availability of different connection geometries provides flexibility to select science trajectories according to the observational priorities of each moon.

The present results advance the science-orbit phase of the Saturnian moon tour developed in ~\cite{pozzi2026low}, where low-energy exploration trajectories in the $J_2$-CR3BP were combined with low-thrust inter-moon transfers. In the tour architecture, manifold trajectories enabled low-energy entry into and departure from the moons' spheres of influence, linking the local science phases to the low-thrust transfer legs. By constructing dynamically continuous science trajectories in an enhanced framework while retaining their global coverage and polar access, the proposed modeling and correction methodology provides a concrete step toward an end-to-end, high-fidelity low-energy tour of Saturn's Inner Large Moons.

Future work includes extending the present framework to ephemeris dynamics, prescribing the motion of both primaries consistently with that of the external perturbing bodies. This will incorporate variations in the Saturn--moon relative motion beyond the adopted mean $J_2$-perturbed elliptic approximation and allow the science trajectories to be refined at the encounter epochs dictated by the tour. Thus, achieving a complete, high-fidelity trajectory design.

\appendix
\section{Additional perturbation-analysis results}
\label{app:perturbation_sensitivity}

This appendix provides additional results on the effects of the initial true anomaly and external-body gravity, complementing the comparisons presented in Section~\ref{subsec:pert_sens_results}. The position and velocity deviations are evaluated after $N=1,5,10$ system periods, as defined in Section~\ref{sec:perturbation_sensitivity}.

\subsection{Initial true anomaly and propagation duration}

Table~\ref{tab:app_phase_horizon} reports the order of magnitude of the minimum and maximum deviations for all ten reference halos at $N=1,5,10$. Twelve initial $\theta_0$ values are tested for each halo (see Eq.\eqref{iniconfig}). At each comparison time, $n$ represents the trajectories that have completed the interval without impacting the target moon.

\begingroup
\small
\setlength{\tabcolsep}{3pt}
\begin{longtable}{@{}lcccccc@{}}
\caption{Orders of magnitude of the $M_e$ deviations for all ten reference halos at $N=1,5,10$.}
\label{tab:app_phase_horizon}\\
\toprule
Halo & $N$ & $n$
& \multicolumn{2}{c}{$d_r$ [km]}
& \multicolumn{2}{c}{$d_v$ [m/s]} \\
\cmidrule(lr){4-5}\cmidrule(l){6-7}
 & & & Minimum & Maximum & Minimum & Maximum \\
\midrule
\endfirsthead
\multicolumn{7}{c}{\tablename~\thetable\ (continued)}\\
\toprule
Halo & $N$ & $n$
& \multicolumn{2}{c}{$d_r$ [km]}
& \multicolumn{2}{c}{$d_v$ [m/s]} \\
\cmidrule(lr){4-5}\cmidrule(l){6-7}
 & & & Minimum & Maximum & Minimum & Maximum \\
\midrule
\endhead
\midrule
\multicolumn{7}{r}{Continued on next page}\\
\endfoot
\bottomrule
\endlastfoot
SMi NL1 & $1$ & $7$ & $10^{3}$ & $10^{4}$ & $10^{2}$ & $10^{2}$ \\
 & $5$ & $7$ & $10^{4}$ & $10^{5}$ & $10^{2}$ & $10^{2}$ \\
 & $10$ & $7$ & $10^{5}$ & $10^{5}$ & $10^{2}$ & $10^{2}$ \\
\addlinespace[3pt]
SMi NL2 & $1$ & $9$ & $10^{3}$ & $10^{4}$ & $10^{2}$ & $10^{2}$ \\
 & $5$ & $9$ & $10^{4}$ & $10^{5}$ & $10^{2}$ & $10^{2}$ \\
 & $10$ & $9$ & $10^{5}$ & $10^{5}$ & $10^{1}$ & $10^{2}$ \\
\addlinespace[3pt]
SEn NL1 & $1$ & $8$ & $10^{3}$ & $10^{3}$ & $10^{2}$ & $10^{2}$ \\
 & $5$ & $8$ & $10^{5}$ & $10^{5}$ & $10^{1}$ & $10^{2}$ \\
 & $10$ & $8$ & $10^{5}$ & $10^{5}$ & $10^{1}$ & $10^{2}$ \\
\addlinespace[3pt]
SEn NL2 & $1$ & $6$ & $10^{3}$ & $10^{4}$ & $10^{2}$ & $10^{2}$ \\
 & $5$ & $6$ & $10^{5}$ & $10^{5}$ & $10^{2}$ & $10^{2}$ \\
 & $10$ & $6$ & $10^{5}$ & $10^{5}$ & $10^{1}$ & $10^{2}$ \\
\addlinespace[3pt]
STe NL1 & $1$ & $12$ & $10^{0}$ & $10^{1}$ & $10^{-1}$ & $10^{0}$ \\
 & $5$ & $12$ & $10^{3}$ & $10^{3}$ & $10^{1}$ & $10^{2}$ \\
 & $10$ & $12$ & $10^{3}$ & $10^{4}$ & $10^{1}$ & $10^{2}$ \\
\addlinespace[3pt]
STe NL2 & $1$ & $12$ & $10^{0}$ & $10^{1}$ & $10^{-1}$ & $10^{0}$ \\
 & $5$ & $12$ & $10^{3}$ & $10^{3}$ & $10^{1}$ & $10^{1}$ \\
 & $10$ & $12$ & $10^{3}$ & $10^{4}$ & $10^{1}$ & $10^{2}$ \\
\addlinespace[3pt]
SDi NL1 & $1$ & $11$ & $10^{3}$ & $10^{4}$ & $10^{2}$ & $10^{2}$ \\
 & $5$ & $11$ & $10^{5}$ & $10^{5}$ & $10^{2}$ & $10^{3}$ \\
 & $10$ & $11$ & $10^{5}$ & $10^{5}$ & $10^{1}$ & $10^{3}$ \\
\addlinespace[3pt]
SDi NL2 & $1$ & $12$ & $10^{3}$ & $10^{4}$ & $10^{2}$ & $10^{2}$ \\
 & $5$ & $12$ & $10^{5}$ & $10^{5}$ & $10^{2}$ & $10^{2}$ \\
 & $10$ & $12$ & $10^{5}$ & $10^{5}$ & $10^{2}$ & $10^{3}$ \\
\addlinespace[3pt]
SRh NL1 & $1$ & $12$ & $10^{2}$ & $10^{4}$ & $10^{1}$ & $10^{2}$ \\
 & $5$ & $12$ & $10^{5}$ & $10^{5}$ & $10^{2}$ & $10^{3}$ \\
 & $10$ & $12$ & $10^{5}$ & $10^{6}$ & $10^{2}$ & $10^{3}$ \\
\addlinespace[3pt]
SRh NL2 & $1$ & $11$ & $10^{3}$ & $10^{4}$ & $10^{2}$ & $10^{2}$ \\
 & $5$ & $11$ & $10^{5}$ & $10^{6}$ & $10^{2}$ & $10^{3}$ \\
 & $10$ & $11$ & $10^{5}$ & $10^{6}$ & $10^{2}$ & $10^{3}$ \\
\end{longtable}
\endgroup

\subsection{Individual and simultaneous external-body responses}

Table~\ref{tab:app_external_bodies} presents the deviations obtained with each of the six perturbing bodies included individually and with all six included together (rows labelled All). All propagations start at the fixed epoch of 1 January 2045, 00:00:00 UTC. Each numerical pair gives the orders of magnitude of $d_r$ [km] and $d_v$ [m/s], respectively. The symbol $\mathrm{I}$ indicates that the trajectory impacts the target moon before the end time.

\begingroup
\small
\setlength{\tabcolsep}{3pt}
\begin{longtable}{@{}llccc@{}}
\caption{Orders of magnitude of the $M_p$ deviations for individual and simultaneous external-body perturbations.}
\label{tab:app_external_bodies}\\
\toprule
Halo & Perturbing body & $N=1$ & $N=5$ & $N=10$ \\
\midrule
\endfirsthead
\multicolumn{5}{c}{\tablename~\thetable\ (continued)}\\
\toprule
Halo & Perturbing body & $N=1$ & $N=5$ & $N=10$ \\
\midrule
\endhead
\midrule
\multicolumn{5}{r}{Continued on next page}\\
\endfoot
\bottomrule
\endlastfoot
SMi NL1 & En & $(10^{2},10^{1})$ & $(10^{4},10^{2})$ & $(10^{5},10^{2})$ \\
SMi NL1 & Te & $({10^{3}},10^{2})$ & $({10^{4}},10^{1})$ & $({10^{5}},10^{1})$ \\
SMi NL1 & Di & $(10^{3},{10^{2}})$ & $(10^{4},{10^{2}})$ & $(10^{5},{10^{2}})$ \\
SMi NL1 & Rh & $\mathrm{I}$ & $\mathrm{I}$ & $\mathrm{I}$ \\
SMi NL1 & Ti & $\mathrm{I}$ & $\mathrm{I}$ & $\mathrm{I}$ \\
SMi NL1 & Sun & $(10^{-2},10^{-2})$ & $\mathrm{I}$ & $\mathrm{I}$ \\
SMi NL1 & All & $(10^{3},10^{2})$ & $(10^{4},10^{1})$ & $(10^{5},10^{1})$ \\
\addlinespace[3pt]
\hline
SMi NL2 & En & $\mathrm{I}$ & $\mathrm{I}$ & $\mathrm{I}$ \\
SMi NL2 & Te & $({10^{3}},{10^{2}})$ & $({10^{5}},10^{2})$ & $({10^{5}},10^{1})$ \\
SMi NL2 & Di & $\mathrm{I}$ & $\mathrm{I}$ & $\mathrm{I}$ \\
SMi NL2 & Rh & $(10^{2},10^{1})$ & $(10^{4},10^{2})$ & $(10^{5},10^{2})$ \\
SMi NL2 & Ti & $(10^{3},10^{2})$ & $(10^{4},10^{2})$ & $(10^{5},10^{1})$ \\
SMi NL2 & Sun & $(10^{1},10^{0})$ & $(10^{5},{10^{2}})$ & $(10^{5},{10^{2}})$ \\
SMi NL2 & All & $(10^{3},10^{2})$ & $(10^{5},10^{2})$ & $(10^{5},10^{1})$ \\
\addlinespace[3pt]
\hline
SEn NL1 & Mi & $(10^{3},10^{2})$ & $(10^{5},10^{2})$ & $(10^{5},10^{2})$ \\
SEn NL1 & Te & $({10^{3}},10^{2})$ & $({10^{5}},10^{1})$ & $({10^{5}},10^{2})$ \\
SEn NL1 & Di & $(10^{3},{10^{2}})$ & $(10^{5},{10^{2}})$ & $(10^{5},{10^{2}})$ \\
SEn NL1 & Rh & $\mathrm{I}$ & $\mathrm{I}$ & $\mathrm{I}$ \\
SEn NL1 & Ti & $(10^{3},10^{1})$ & $(10^{5},10^{2})$ & $(10^{5},10^{1})$ \\
SEn NL1 & Sun & $(10^{0},10^{-1})$ & $(10^{5},10^{2})$ & $(10^{5},10^{2})$ \\
SEn NL1 & All & $(10^{3},10^{2})$ & $(10^{5},10^{1})$ & $(10^{5},10^{2})$ \\
\addlinespace[3pt]
\hline
SEn NL2 & Mi & $\mathrm{I}$ & $\mathrm{I}$ & $\mathrm{I}$ \\
SEn NL2 & Te & $({10^{3}},{10^{2}})$ & $({10^{5}},10^{2})$ & $({10^{5}},10^{2})$ \\
SEn NL2 & Di & $(10^{3},10^{1})$ & $(10^{5},10^{2})$ & $(10^{5},10^{2})$ \\
SEn NL2 & Rh & $(10^{3},10^{2})$ & $(10^{5},10^{2})$ & $(10^{5},10^{2})$ \\
SEn NL2 & Ti & $(10^{3},10^{2})$ & $(10^{5},10^{2})$ & $(10^{5},10^{2})$ \\
SEn NL2 & Sun & $(10^{1},10^{0})$ & $(10^{5},{10^{2}})$ & $(10^{5},{10^{2}})$ \\
SEn NL2 & All & $(10^{3},10^{2})$ & $(10^{5},10^{2})$ & $(10^{5},10^{2})$ \\
\addlinespace[3pt]
STe NL1 & Mi & $(10^{3},10^{2})$ & $(10^{5},10^{2})$ & $(10^{5},10^{2})$ \\
STe NL1 & En & $({10^{4}},{10^{2}})$ & $({10^{5}},{10^{3}})$ & $({10^{5}},10^{2})$ \\
STe NL1 & Di & $(10^{3},10^{2})$ & $(10^{5},10^{2})$ & $(10^{5},{10^{2}})$ \\
STe NL1 & Rh & $\mathrm{I}$ & $\mathrm{I}$ & $\mathrm{I}$ \\
STe NL1 & Ti & $\mathrm{I}$ & $\mathrm{I}$ & $\mathrm{I}$ \\
STe NL1 & Sun & $(10^{1},10^{0})$ & $(10^{5},10^{2})$ & $(10^{5},10^{2})$ \\
STe NL1 & All & $(10^{4},10^{2})$ & $(10^{5},10^{3})$ & $(10^{5},10^{2})$ \\
\addlinespace[3pt]
\hline
STe NL2 & Mi & $(10^{3},10^{2})$ & $\mathrm{I}$ & $\mathrm{I}$ \\
STe NL2 & En & $({10^{3}},10^{2})$ & $(10^{5},10^{2})$ & $(10^{5},10^{2})$ \\
STe NL2 & Di & $(10^{3},10^{2})$ & $(10^{5},10^{2})$ & $(10^{5},10^{2})$ \\
STe NL2 & Rh & $(10^{3},10^{2})$ & $(10^{5},10^{2})$ & $(10^{5},10^{2})$ \\
STe NL2 & Ti & $(10^{3},{10^{2}})$ & $(10^{5},10^{2})$ & $(10^{5},10^{2})$ \\
STe NL2 & Sun & $(10^{1},10^{0})$ & $({10^{5}},{10^{3}})$ & $({10^{5}},{10^{2}})$ \\
STe NL2 & All & $(10^{3},10^{2})$ & $(10^{5},10^{2})$ & $(10^{5},10^{2})$ \\
\addlinespace[3pt]
\hline
SDi NL1 & Mi & $(10^{2},10^{1})$ & $({10^{5}},10^{2})$ & $({10^{5}},{10^{2}})$ \\
SDi NL1 & En & $(10^{3},10^{2})$ & $(10^{5},10^{2})$ & $(10^{5},10^{2})$ \\
SDi NL1 & Te & $({10^{4}},{10^{2}})$ & $(10^{5},{10^{2}})$ & $(10^{5},10^{2})$ \\
SDi NL1 & Rh & $(10^{3},10^{2})$ & $\mathrm{I}$ & $\mathrm{I}$ \\
SDi NL1 & Ti & $\mathrm{I}$ & $\mathrm{I}$ & $\mathrm{I}$ \\
SDi NL1 & Sun & $(10^{1},10^{0})$ & $(10^{5},10^{2})$ & $(10^{5},10^{2})$ \\
SDi NL1 & All & $(10^{3},10^{2})$ & $(10^{5},10^{2})$ & $(10^{5},10^{2})$ \\
\addlinespace[3pt]
\hline
SDi NL2 & Mi & $(10^{2},10^{1})$ & $(10^{5},10^{2})$ & $(10^{5},10^{2})$ \\
SDi NL2 & En & $\mathrm{I}$ & $\mathrm{I}$ & $\mathrm{I}$ \\
SDi NL2 & Te & $(10^{3},{10^{2}})$ & $(10^{5},10^{2})$ & $(10^{5},10^{2})$ \\
SDi NL2 & Rh & $(10^{3},10^{2})$ & $(10^{5},10^{2})$ & $(10^{5},10^{2})$ \\
SDi NL2 & Ti & $({10^{3}},10^{2})$ & $(10^{5},10^{2})$ & $(10^{5},10^{2})$ \\
SDi NL2 & Sun & $(10^{1},10^{0})$ & $({10^{5}},{10^{3}})$ & $({10^{5}},{10^{2}})$ \\
SDi NL2 & All & $\mathrm{I}$ & $\mathrm{I}$ & $\mathrm{I}$ \\
\addlinespace[3pt]
\hline
SRh NL1 & Mi & $(10^{2},10^{1})$ & $(10^{5},10^{2})$ & $(10^{5},{10^{3}})$ \\
SRh NL1 & En & $(10^{3},10^{2})$ & $(10^{5},10^{2})$ & $(10^{5},10^{2})$ \\
SRh NL1 & Te & $(10^{4},10^{2})$ & $(10^{5},10^{2})$ & $({10^{6}},10^{2})$ \\
SRh NL1 & Di & $({10^{4}},{10^{2}})$ & $({10^{5}},{10^{3}})$ & $(10^{5},10^{2})$ \\
SRh NL1 & Ti & $(10^{4},10^{2})$ & $(10^{5},10^{2})$ & $(10^{6},10^{2})$ \\
SRh NL1 & Sun & $(10^{2},10^{0})$ & $(10^{5},10^{2})$ & $(10^{5},10^{3})$ \\
SRh NL1 & All & $(10^{4},10^{2})$ & $(10^{5},10^{3})$ & $(10^{5},10^{2})$ \\
\addlinespace[3pt]
\hline
SRh NL2 & Mi & $(10^{2},10^{1})$ & $(10^{5},10^{2})$ & $(10^{5},10^{2})$ \\
SRh NL2 & En & $(10^{3},10^{2})$ & $\mathrm{I}$ & $\mathrm{I}$ \\
SRh NL2 & Te & $(10^{3},10^{2})$ & $(10^{5},10^{2})$ & $({10^{6}},10^{2})$ \\
SRh NL2 & Di & $(10^{4},10^{2})$ & $(10^{5},10^{3})$ & $(10^{5},10^{2})$ \\
SRh NL2 & Ti & $({10^{4}},{10^{2}})$ & $(10^{5},10^{2})$ & $(10^{5},{10^{3}})$ \\
SRh NL2 & Sun & $(10^{2},10^{1})$ & $({10^{5}},{10^{3}})$ & $(10^{5},10^{2})$ \\
SRh NL2 & All & $(10^{4},10^{2})$ & $(10^{5},10^{2})$ & $(10^{5},10^{2})$ \\
\addlinespace[3pt]
\end{longtable}
\endgroup

\section*{Acknowledgment}
This research was funded by the Polar Research Center (PRC), Khalifa University of Science and Technology (KU-PRC).


\end{document}